\pdfoutput=1
\documentclass[journal]{IEEEtran}

\usepackage{enumerate}
\usepackage{cite}
\usepackage{algorithm}
\usepackage{algpseudocode}
\usepackage[pdftex]{graphicx}
\DeclareGraphicsExtensions{.pdf,.jpeg,.png}
\usepackage[cmex10]{amsmath}
\usepackage{cases}
\usepackage{array}
\usepackage[caption=false,font=footnotesize]{subfig}
\usepackage{amssymb}
\usepackage[bookmarks=true,pageanchor,hidelinks,hyperfootnotes=false]{hyperref}
\usepackage{bm}
\usepackage{xspace}
\usepackage{accents}
\usepackage{multirow}
\usepackage{eso-pic}

\newcommand{\ie}{\emph{i.e.,}\xspace}
\newcommand{\eg}{\emph{e.g.,}\xspace}

\newtheorem{theorem}{Theorem}
\newtheorem{proposition}{Proposition}
\newtheorem{definition}{Definition}
\newtheorem{lemma}{Lemma}
\newtheorem{remark}{Remark}
\newtheorem{example}{Example}

\IEEEoverridecommandlockouts

\begin{document}
\AddToShipoutPictureFG*{%
  \AtPageUpperLeft{%
    \put(\LenToUnit{\dimexpr 1in+\hoffset+\oddsidemargin\relax},\LenToUnit{-24pt}){%
      \parbox[t]{\textwidth}{\centering\scriptsize This work has been accepted for publication in \emph{IEEE Transactions on Automatic Control}. \copyright~2027 IEEE. Personal use of this material is permitted. Permission from IEEE must be obtained for all other uses, in any current or future media, including reprinting/republishing this material for advertising or promotional purposes, creating new collective works, for resale or redistribution to servers or lists, or reuse of any copyrighted component of this work in other works.}}}}
\pagenumbering{arabic}

{\title{
{Optimal Threshold Policy for
{Deadline}
Scheduling on {Tandem} Servers
}
}}
\author{Liangliang Hao, {\it Member, IEEE},
Yunjian Xu, {\it Member, IEEE},
Lang Tong, {\it Fellow, IEEE}
\thanks{
The preliminary results of this paper were presented at the PESGM 2024 meeting \cite{Hao2024reinforcement}.
L. Hao is with the School of Control Science and Engineering, Shandong University, Jinan, China,
Y. Xu is with the Department of Mechanical and Automation Engineering,
Chinese University of Hong Kong, Hong Kong SAR,
and L. Tong is with the School of Electrical and Computer Engineering,
Cornell University, Ithaca, NY, USA.
{({\it Corresponding author: Liangliang Hao}).}
Emails: llhao@sdu.edu.cn, yjxu@mae.cuhk.edu.hk, lt35@cornell.edu.
This work was supported in part by ARPA-E under contract DE-AR0001572,
National Natural Science Foundation of China (Grant No. 62503284), Shandong Provincial Natural Science Foundation (Grant No. ZR2024QF242),
and Key R\&D Program of Shandong Province (Grant No. 2026CXGC010305).
The work of Y. Xu was supported by the ``1+1+1'' CUHK-CUHK(SZ)-GDSTC Joint Collaboration Fund under Grant 2026A05050.
}}

\maketitle
\thispagestyle{empty}

\begin{abstract}
We study {deadline} scheduling on a tandem processing system with {tandem} servers and multiple exit points (\eg {departing locations}), where each job can be processed by a subset of servers sequentially before departure at {individual exits}.
Our focus is on the expected {system cost} minimization based on jobs'
workloads, departing exits, and random {servers' capacities}.
{As a constrained Markov decision process with {large} action space, this problem presents exponentially growing complexity for standard dynamic programming and stochastic optimization approaches.}
This complexity is further compounded by the {spatial dependencies} among tandem servers, and the difficulty of accurately modeling uncertainties in jobs' {workloads} and {servers' capacities}.
We propose an optimal {threshold policy} that leverages jobs' {spatial exit information}, significantly {reducing} the action space dimensionality while preserving optimality.
{To address modeling uncertainty in large-scale tandem processing systems, we develop a scalable, threshold-structured Proximal Policy Optimization {(TS-PPO)} algorithm for learning optimal service thresholds.}
Numerical results demonstrate that the proposed scheduling algorithm outperforms multiple benchmarks by {4.7}-52.4\% cost reduction under various load scenarios.
\end{abstract}


\section{Introduction}
Deadline scheduling considers scenarios where jobs with different workloads can be delayed {for processing} before their deadlines.
Typically, unfinished jobs {incur} penalties, but the scheduling flexibility allows for strategic resource allocation to reduce {the} processing cost.

This work focuses on deadline scheduling on $N$ sequentially arranged servers with $M$ designated exit points (\eg departing locations).
Jobs can arrive at any server, traverse a subset of servers sequentially, and must be completed before reaching their designated exits.
Preemption is allowed, but each job can be processed by one server at a time.
{Each server can process multiple jobs simultaneously, subjected to its resource capacity.}
Servers' {capacities} fluctuate randomly over time due to {stochastic} resource availability, and the system operator {aims} to minimize the expected {system} cost including the processing cost for resource consumption, as well as the non-completion penalties, over an infinite scheduling horizon.

{Deadline scheduling on tandem servers arises in many applications, including:
(i) dynamic wireless charging, where electric vehicles draw energy from a sequence of charging road segments before their designated exits \cite{Hao2024reinforcement, Soare2022a};
(ii) manufacturing lines, where workpieces pass through processing stations toward pickup gates with per-order due-dates \cite{wu2017analysis, andrad2023optimal};
(iii) multi-relay transmission, where packets hop through sequential relays toward sinks under hard deadlines \cite{amuthan2018dynamic, Neeraj2023congestion};
and (iv) serial inventory control \cite{kim2015optimalExpediting, shen2022optimal}.
Despite different physical resources, these settings share the same structure: a common service type, multiple exits, sequential traversal, and per-job deadlines.}

Challenges for {deadline} scheduling with {tandem} servers arise due to {jobs'} movement, unknown system stochasticity, and {the computational} complexity of optimization.
First, jobs' movement over servers introduces spatial dependencies.
As servers are ordered in sequence, the processing rate on one server directly impacts optimal scheduling decisions of the subsequent servers \cite{yang2019communication, ahmadov2018cloud}.
Additionally, inherent stochasticity lies in jobs' arrivals, workloads, and {servers' capacities}, often with unknown dynamics \cite{WANG2024Quadratic}, \cite{BI2023Stochastic}.
{Further}, the studied {deadline} scheduling on {tandem} servers faces the curse of dimensionality with exponentially growing state and action spaces.
{Conventional} model-based optimization or stochastic control methods,
like dynamic programming \cite{XIE2024optimal} and derivative approaches \cite{bai2019Variable}, are ineffective for finding optimal {scheduling} decisions for large-scale applications.

This article investigates threshold-type control policies for job scheduling, an important class of policies offering great computational advantages over stochastic dynamic programming \cite{luh2002threshold, bell2001dynamic, Na2019TASE, bhulai2003queueing, roy2021online}.
Instead of exploring the entire joint action space, threshold-type control policies directly derive server-specific processing rates {based on optimized threshold values on workloads}, which decouples the action space from the number of jobs.
{Examples include time-out threshold policy for queuing {length} control  \cite{StahlbuhkTIT2021}, evolving thresholds for online resource allocation \cite{hwang2021online}, and threshold-based rule for inventory management \cite{sarhangian2018threshold}.}
Although computationally tractable, threshold-type control policies typically result in suboptimal performance except in a few specific cases.

\subsection{Related Works}
{This work is related to literature on deadline scheduling, {tandem servers},
and {threshold-type policies}. }

{
The deadline scheduling on multiple servers has been considered in extensive literature (see surveys \cite{davis2011survey} and \cite{arunarani2019task}).
It is well-known that the earliest deadline first (EDF) policy \cite{liu1973scheduling} and the least-laxity first (LLF) policy \cite{Dertouzos1974ControlRT} are generally {suboptimal when} it is infeasible to finish all jobs before their deadlines.
{An} enhanced priority-based deferrable job scheduling policy is proposed in \cite{bitar2016deadline}, {showing} that a less laxity and longer remaining service time rule is optimal under convex non-completion penalties.
Similarly, optimal or asymptotic optimal index policies are proposed for deadline scheduling under constant  \cite{Graczova2014} and varying \cite{Hao2020TAC} service rate limits.
The authors {of} \cite{singh2018throughput} exploit optimal decentralized policies to schedule packet transmissions under deadline constraints.
However, existing works in the context of deadline scheduling rarely address the challenge of dependencies between servers in {a tandem processing system}.
}

{Existing literature on tandem processing systems has been largely focused on queuing analysis, {for} two stages \cite{andrad2023optimal, guerouahane2017m, zhong2024capacity, luzon2016minimum, zhang2012optimal}, {and} multiple stages \cite{wu2017analysis, Kadioglu2019Product, Samuel2018Effects, tu2020real, song2022smart} systems.
The authors of \cite{luzon2016minimum} investigate the optimal capacity allocation in a two-server tandem system to minimize flow time.
\cite{zhang2012optimal} derives a threshold-based admission control policy for a two-station tandem loss queue under Markovian assumptions.
Reference \cite{tu2020real} proposes a dynamic bottleneck control mechanism for serial servers to maximize steady-state throughput.
The authors in  \cite{song2022smart} introduce intelligent ordering and expediting policies for multi-source inventory systems.
{While these studies offer valuable contributions to tandem queuing,
{they generally do not explicitly account for job-dependent deadlines and the associated interplay between per-job time constraints and the processing dependencies among servers.}
 }}

{Among prior tandem-queue work that shares our flexible-server setting, \cite{iravani1997two} derives a triple-threshold near-optimal policy for a two-stage moving-server tandem under Poisson arrivals, \cite{andrad2023optimal} establishes a threshold-form optimal server-assignment policy for a two-station tandem with abandonments, and \cite{andradottir2012flexible} proves the optimality of multiple-threshold policies in tandem lines with setup costs. These works target server assignment, holding/switching costs, or throughput in stationary or long-run criteria, and none of them incorporates job-dependent hard deadlines, multiple designated exits, or convex non-completion penalties that jointly drive the form of our exit-contingent threshold.}

We formulate {the} deadline scheduling on tandem servers as a stochastic dynamic program. To mitigate the curse of dimensionality, threshold-type policies have emerged as a promising approach for characterizing optimal control structures \cite{StahlbuhkTIT2021, hwang2021online, sarhangian2018threshold, Na2019TASE, Xu2016, Hao2022TII, JIN2024111545}.
{The {authors} of \cite{sarhangian2018threshold} analyze the performance of threshold-based allocation policies for managing red blood cell inventory in a blood bank.
\cite{Na2019TASE} {proposes} a threshold-based reverse referral policy to optimize patient flow in a tiered hospital system.}
In a most closely related work, the authors of \cite{JIN2024111545} characterize optimal threshold policies for deadline scheduling with parallel servers.
The incorporation of tandem servers and the sequential processing dependencies significantly complicates the scheduling,
rendering the results and techniques in \cite{JIN2024111545} inapplicable to the model in this work.

{This work is also related to workload-modulated queues, queue network policies, and state-decomposition methods. In workload-modulated queues, the arrival or service rate depends on the instantaneous workload. The authors in \cite{sakuma2021workload} analyze a single-server queue whose processing speed is piecewise constant in the current workload, the storage models of \cite{boxma2021affine} have input and release rates that are affine in the current level, and diffusion approximations with near-optimal concurrency controls for processor-sharing queues are developed in \cite{gupta2022processor}. These works characterize stationary workload distributions and their scaling limits, whereas we optimize per-job scheduling under hard deadlines and convex non-completion penalties. For queue networks, the authors in \cite{fuller2020learning} apply an agent-based learning simulation. For large Markov decision processes, the method of \cite{alexandre2025solving} uses state-space decomposition and time aggregation. We instead establish an optimal threshold structure that reduces the action space.}

\subsection{Summary of Results}

First, we construct a
dynamic model for {deadline} scheduling on {tandem servers}, explicitly incorporating job-dependent deadlines, stochastic arrivals, {workload}s, and random {servers' capacities}.
{Our} scheduling model captures the crucial sequential processing dependencies {inherent in tandem processing systems} with a common service type, where each job moves over servers sequentially and must be processed by {a subset of servers within the tandem line} before its deadline.
{Our model distinctively utilizes job exit information (such as departure locations and times) to determine optimal scheduling decisions - a crucial feature absent in existing tandem models, which primarily focus on server-dependent processing times and queuing dynamics.}

{The major theoretical contribution of this work is the establishment of a low-dimensional, {optimal} {\it {exit-contingent} threshold policy} for optimal deferrable job scheduling on tandem servers.
The proposed {exit-contingent} threshold policy
indicates that all jobs with the same exit {are} processed such that their remaining workloads approach a common threshold {on each server of the tandem processing system}.
{The proposed exit-contingent threshold policy exploits system symmetry by aggregating jobs with identical exits on tandem servers, thereby avoiding suboptimal actions that unnecessarily differentiate between jobs with similar expected impacts on cost-to-go functions.}
The proposed {exit-contingent} threshold-type control {structure significantly reduces} the action space dimensionality from exponential (in the number of jobs) to linear (in the number of exits), enabling {the development of scalable computational approaches for} large-scale tandem processing systems.
}

We establish the optimality of the proposed {exit-contingent} threshold policy (under convex non-completion penalties) through rigorous mathematical analysis.
{Intuitively}, we show that the optimality of the proposed {exit-contingent} threshold policy stems from its ability to minimize both the total resource consumption and the variance of remaining workloads of jobs with identical exits.
Consequently, the expected total system cost, comprising resource consumption costs and convex non-completion penalties, is minimized due to majorization theory {(}cf. Section \ref{sec:MethodOptimality}).
{We present a simple example demonstrating that assigning shared threshold values to jobs with identical exits in the tandem processing system is crucial for cost minimization, as differentiated workload targets can lead to suboptimality.}

{Last but not least, we propose a scalable, model-free approach that integrates our derived {exit-contingent} threshold structures with deep reinforcement learning (DRL), which addresses the
challenge of
scheduling in complex
tandem systems where precise model knowledge may be unavailable.
{We propose a threshold-structured Proximal Policy Optimization (TS-PPO) algorithm, by incorporating our theoretically derived exit-contingent threshold structures into the PPO architecture \cite{schulman2017proximal}. This imbues the learning process with valuable prior knowledge, enabling a reduced action space, constrained policy search within promising regions, accelerated convergence, and enhanced generalization.}
Our numerical results demonstrate that the proposed {TS-PPO} approach significantly improves both the convergence rate and testing performance, achieving a $15.2-52.4\%$ cost reduction compared to several baseline scheduling algorithms in both heavily overloaded and underloaded scenarios.}

The rest of this paper is organized as follows. We formulate the scheduling problem as a Markov decision process (MDP) in Section \ref{sec:system}.
In Section \ref{sec_threshold}, we propose the
{exit-contingent threshold policy}, {and establish its optimality in Section \ref{sec:MethodOptimality}}.
We propose the learning-based threshold learning method, TS-PPO, in Section \ref{sec:learning}.
We demonstrate numerical results in Section \ref{sec:Simulation}, and
conclude the paper in Section \ref{sec_conclusion}.

\section{Problem Formulation}\label{sec:system}
\begin{figure*}[thpb]
\centering
\includegraphics[width=0.6\textwidth, angle=0]{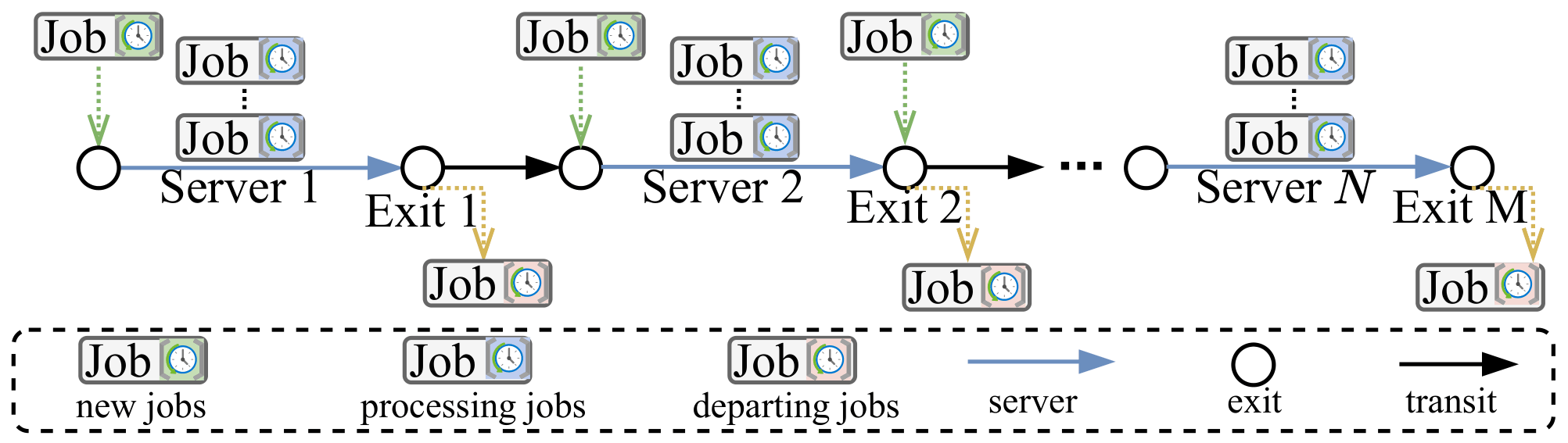}
\caption{{Deadline scheduling on a tandem processing system.
}
}\label{DWC_highwayModel}
\end{figure*}

We consider deadline scheduling on
a linear sequence of $N$ servers {that offer the same type of service under different processing rates and capacities} and $M$ designated exit points.
Jobs arrive at the system and traverse servers sequentially, with each job having a predetermined processing time at each server (\ie deadline).
Fig. \ref{DWC_highwayModel} illustrates the studied tandem system.

{\subsection{Model and Assumptions}}
{
The tandem system consists of the following ingredients:
\begin{enumerate}
\item[1)] \textbf{Tandem servers:} $N$ servers offering the same type of service are arranged in sequence,
(e.g., charging road segments);
Each server $n$ has a per-job processing rate limit $\Lambda_n$ and a stochastic resource capacity $g_{n,t}$.
 (e.g., the available charging power).
\item[2)] \textbf{Exits:} each server is followed by an exit point (e.g., a highway off-ramp), at which a job may leave the system.
\item[3)] \textbf{Job arrivals:} job $i$ can join the tandem system at any server, with a workload $d^i$ (e.g., its energy demand) and a designated exit $e^i$. The system holds at most $I$ jobs at any time, reflecting physical limits such as the capacity of a road segment or the buffer size of a production line.
\item[4)] \textbf{Job processing:} the job is processed by the server it currently occupies; preemption is allowed, and a server processes multiple jobs in parallel within its capacity.
\item[5)] \textbf{Job traversal among servers:} the job stays on server $n$ for an exogenous traversal time of $\bar{\tau}^i_n$ timeslots (e.g., the time to traverse a charging road segment); the remaining sojourn time $\ell^i_t$ counts down this stay, initialized at $\bar{\tau}^i_n$ upon entering server $n$.
\item[6)] \textbf{Job departure:} when the stay on server $n$ expires, the job enters the next server $n+1$, or leaves the system if server $n$ hosts its designated exit $e^i$.
\item[7)] \textbf{Cost:} processing consumes resources at unit price $c$, and a convex penalty $q(\cdot)$ is charged on the workload left unfinished at the exit.
\end{enumerate}
}

The MDP formulation is based on the following nominal assumptions:
\begin{enumerate}
\item[A.1] \textbf{Convex non-completion penalty:}
{A convex, increasing non-completion penalty $q(d)$ is incurred for a job with unfinished workload $d$ when departing at its exit.}
\item[A.2] \textbf{Discretized time horizon:} The continuous MDP operates with discrete-time intervals of length $\Delta t$ for state transitions and control decisions.
\item[{A.3}] {\textbf{Common service type:} the servers offer the same type of service, so that the remaining workload of a job can be processed by any server it visits and is completed jointly by these servers. Their per-job rate limits $\Lambda_n$ and resource capacities $g_{n,t}$ need not be identical.}
\item[{A.4}] {\textbf{Exogenous resource capacities:} the stochastic capacities $g_{n,t}$ are mutually independent across servers and are unaffected by the control actions and system states.}
\end{enumerate}

Assumption A.1 employs a convex non-completion penalty function to reflect the increasing cost of unmet {workload}s \cite{Hao2020TAC}, \cite{Hao2022TII}, \cite{Xu2016}.
Discretization of the time horizon in A.2 enables decision-making at discrete intervals while a sufficiently small $\Delta t$ approximates continuous behavior. {Without loss of generality, we set $\Delta t = 1$ throughout, so that $a^i_{n,t}$ denotes the workload processed by job $i$ in a single timeslot.}
Finally, the statistical independence in Assumption {A.4} is {necessary} for stochastic optimal scheduling \cite{cai2005dynamically}, \cite{jia2020structural}.

{As a concrete example, consider dynamic wireless charging on a highway. The servers are consecutive charging road segments, and the exits are the off-ramps. An electric vehicle $i$ enters at some segment with an energy demand $d^i$ and a designated off-ramp $e^i$. It draws power while driving along a segment, at a rate at most $\Lambda_n$ per vehicle and at most $g_{n,t}$ in total on that segment. The vehicle stays on segment $n$ for the $\bar{\tau}^i_n$ timeslots needed to traverse it and then moves to the next segment. It cannot skip a segment, and it cannot stay on one to receive further service. Upon reaching its off-ramp, the vehicle leaves the highway, and any energy left unmet is charged the penalty $q(\cdot)$.}

\subsection{Markov Decision Process}\label{sec:ModelMdp}
We now formulate the {deadline} scheduling on {tandem} servers as a constrained MDP by defining its states, actions, constraints, system dynamics, stage cost, and objective.

\textbf{State}:
The state of jobs is represented by a vector $\bm{x}_t \doteq \{x_t^i\}_{i=1}^{I}$, where $x_t^i$ denotes the state of {the $i$-th job} in the system.
Each {individual state} $x_t^i$ is defined as follows:
\begin{equation}\label{eq:QueueState}
x^i_t =
\begin{cases}
(0, 0, 0),
& \text{if {$i$th job is dummy}} ,\\
(e^i, \ell^i_t, d^i_t), & \text{otherwise},
\end{cases}
\end{equation}
where $e^i \in \{1, 2, \dots, M\}$ represents the exit index of job $i$, $\ell^i_t$ denotes the {remaining sojourn time of job $i$ on its current server, determined by the physical traversal and independent of processing decisions (cf. Section \ref{sec:system})}, and $d^i_t$ is the remaining {workload} (\emph{e.g.,} energy demand for EV charging) of job $i$ at the beginning of timeslot $t$. {Note that we introduce dummy jobs with states $(0, 0, 0)$ for consistent state space.}

In addition to the state vector $\bm{x}_t$, we denote the vector of available {resources across all servers} as $\bm{g}_t \doteq \{g_{n,t}\}_{n=1}^N$.
Resource on each server, $g_{n, t}$, is assumed to be independent of control actions and states on other servers, as in {Assumption A.4}.
The price for each unit of resource procured by all servers is denoted by $c$.

The system state for the MDP is defined as $\bm{s}_t = \{\bm{x}_t, \bm{g}_t\} \in \mathcal{S}$, where $\mathcal{S}$ represents the system's state space.

\textbf{Action}:
Let $\mathcal{K}_{n}(\bm{s}_t)$ denote the set of jobs on server $n$ under state $\bm{s}_t$.
The action at stage $t$ is a $I$-dimensional vector
\[
\bm{a}_t = \{a_{n,t}^i \mid \forall \; i \in \mathcal{K}_{n}(\bm{s}_t), n\},
\]
where $a_{n, t}^i$ represents the continuous processing rate for job $i \in \mathcal{K}_{n}(\bm{s}_t)$ on server $n$.

\textbf{Constraints}:
The processing rate for job $i \in \mathcal{K}_{n}(\bm{s}_t)$ is constrained by a rate limit $\Lambda_n$ on server $n$:
\begin{equation}\label{eq:action1}
0 \leq a_{n, t}^i \le \Lambda_n , \quad \forall \, i, n, t.
\end{equation}
Additionally, the processing rate for each job must not exceed its remaining {workload}:
\begin{equation}\label{eq:action2}
a_{n, t}^i  \leq d_t^i , \quad \forall \, i\in \mathcal{K}_{n}(\bm{s}_t), n, t.
\end{equation}
Furthermore, the maximum resource consumed {on} each {server} is subject to {its stochastic resource capacity}:
\begin{equation}\label{eq:action3}
 \sum\nolimits_{i \in \mathcal{K}_{n}(\bm{s}_t)}  a_{n, t}^i   \leq  g_{n, t}, \quad \forall \, n, t.
\end{equation}

We define the set of feasible {action space} under state $\bm{s}_t$ as:
\begin{equation}\label{eq_chargingset}
\mathcal{A}(\bm{s})\doteq \big \{\bm{a}_t
\mid \text{Eqs. } \eqref{eq:action1}, \eqref{eq:action2}, \eqref{eq:action3} \big \}.
\end{equation}
{This continuous action space is $I$-dimensional, determined by the number of jobs the system can hold, which poses computational challenges for large-scale systems.}

\textbf{State dynamics:}
Before reaching its exit, each job $i$'s remaining {workload} evolves as follows:
\begin{equation}\label{eq_dynamics}
d^i_{t+1} = d^i_t- a_{n, t}^i, \quad \forall \, i \in \mathcal{K}_{n}(\bm{s}_t), t.
\end{equation}
{The evolution of job $i$'s {location and remaining sojourn time on the tandem servers is} deterministic.}
{We let $n^i_t \in \{1, \dots, N\} \cup \{\emptyset\}$ denote the index of the server on which job $i$ resides at timeslot $t$, where $\emptyset$ indicates that the job has departed from the system. Job $i$ stays on its current server while $\ell^i_t > 1$. At its last timeslot ($\ell^i_t = 1$), the next location $n^i_{t+1}$ is the following server, or $\emptyset$ if job $i$ has reached its designated exit $e^i$:
\begin{equation}\label{eq_location}
n^i_{t+1} =
\begin{cases}
n^i_t, & \text{if } \ell^i_t > 1, \\
n^i_t + 1, & \text{if } \ell^i_t = 1 \text{ and } n^i_t < e^i, \\
\emptyset, & \text{if } \ell^i_t = 1 \text{ and } n^i_t = e^i,
\end{cases}
\end{equation}
The remaining sojourn time decreases by one per timeslot, and is reset to the traversal time $\bar{\tau}^i_{n^i_t + 1}$ of the next server (cf. Section \ref{sec:system}) when the job moves on:
\begin{equation}\label{eq_sojourn}
\ell^i_{t+1} =
\begin{cases}
\ell^i_t - 1, & \text{if } \ell^i_t > 1, \\
\bar{\tau}^i_{n^i_t + 1}, & \text{if } \ell^i_t = 1 \text{ and } n^i_t < e^i, \\
0, & \text{if } \ell^i_t = 1 \text{ and } n^i_t = e^i,
\end{cases}
\end{equation}
}
At the beginning of timeslot $t+1$, a new job may arrive with {workload} $d'$, {sojourn time} $\ell'$, and exit $e'$ on a server ({cf. Figure \ref{DWC_highwayModel} for illustration of job's arrival and departure}).

System uncertainty arises from jobs' arrivals, {workload}s, and resource capacities, all modeled as exogenous Markovian processes independent of {the scheduling decision made by the tandem processing system operator}.

\textbf{Stage cost:}
Let $\mathcal J_n(\bm{s}_t) \subseteq \mathcal{K}_n(\bm{s}_t)$ represent the set of jobs departing {the tandem processing system} at the end of timeslot $t$.
The stage cost at timeslot $t$ is then given by
\begin{equation}\label{eq:cost}
\begin{aligned}
r(\bm{s}_t,  \bm{a}_t)
& = \sum_n
 \sum\nolimits_{i \in \mathcal{K}_{n}(\bm{s}_t)}  a_{n,t}^i \cdot c  \\
& \quad + \sum\nolimits_{i \in \mathcal{J}_{n}(\bm{s}_t)} q \big (d^i_{t} - a_{n, t}^i \big ),
\end{aligned}
\end{equation}
where the first term denotes the total processing cost under resource price $c$, and the second term {collects the non-completion penalties incurred when unfinished jobs depart at their exits}.

\textbf{Objective:}
Let $\bm{\pi}: \bm{s} \mapsto \bm{a}$ denote a stationary control policy\footnote{
{
{Under the conditions of discounted rewards, ergodic state space, and bounded rewards (as in our settings), an optimal stationary deterministic policy is guaranteed to exist for infinite-horizon MDPs \cite{puterman2014markov}.
}
}
}.
Given the initial system state $\bm{s}_0$,
the value function at state $\bm{s} \in \mathcal{S}$ under policy $\pi$ is:
 \begin{equation}\label{eq:J}
 \begin{aligned}
V^{\bm{\pi}} (\bm{s})  = \mathbb{E} \left[ \sum\nolimits_{t=0}^{\infty} \beta^t r \big (\bm{s}_t, {\pi}(\bm{s}_t) \big) \mid \bm{s}_0 \right],
\end{aligned}
\end{equation}
where $0 < \beta < 1$ is the discount factor, and the expectation is taken over randomness in arrivals, {workload}s, and resource capacities.

We let $V^*(\bm{s})$ be the optimal value function:
\begin{equation}\label{eq:bellman_optimality}
V^*(\bm{s}) = \min_{\bm{a} \in \mathcal{A}(\bm{s})} \Big\{ r(\bm{s}, \bm{a}) + \beta \mathbb{E}_{\bm{s}' \sim {P}(\cdot \mid \bm{s}, \bm{a})} \big[V^*(\bm{s}') \big] \Big\},
\end{equation}
where {$P(\bm{s}'\mid \bm{s},\bm{a})$} denotes the transition probability.
We say a policy $\pi^*$ is optimal if and only if $V^{\pi^*} (\bm{s})= V^*(\bm{s})$ for all states $\bm{s} \in \mathcal{S}$.

The scheduling problem is therefore formulated as {an} infinite horizon MDP {$(\mathcal{S}, \mathcal{A}, P, R, \beta)$}.
Conventional solutions like dynamic programming suffer from the curse of dimensionality.

\section{Threshold Policy}\label{sec_threshold}
This section explores general threshold-type control policies and proposes a specialized  {exit-contingent} threshold policy for {deadline} scheduling on {tandem} servers.

\subsection{Threshold-type Control Structures}
The high-dimensional action space of the constrained MDP
presents a computational challenge. Threshold-type policies, which partition the action space into manageable regions, offer a scalable solution {for large-scale job scheduling {scenarios}}.

{A} general threshold-type control {policy for job scheduling is} defined in Definition \ref{def:generalThresholdPolicy}.

\begin{definition}[Threshold-type Control Policies \cite{bell2001dynamic}]\label{def:generalThresholdPolicy}
Under state $\bm{s}$, for each server $n$
with the threshold \( \theta_n \), the {processing} rate under a threshold-type control policy satisfies:
\begin{align}
&\sum_{i\in\mathcal{K}_n(\bm{s})} a_n^i \leq \theta_n, \quad \forall \; {n}, \\
&a_n^i \leq \theta_n - \sum_{ k \in \mathcal{K}_n(\bm{s}),  k \neq i} a_n^k, \quad \forall \; i , n ,
\end{align}
{where \( a_n^i \) {denotes} the processing rate for job \( i \) {on} server \( n \),
and $\mathcal{K}_n(\bm{s})$ is the set of jobs on server $n$.}
\end{definition}

By replacing decision variables from processing rates $\bm{a}$ to thresholds $\bm{\theta}$, threshold-type policies reduce the control action dimensionality from the number of jobs ($I$) to the number of servers ($N$), simplifying implementation and computation\footnote{
{It is worth noting that various threshold policy structures exist for different models and applications \cite{StahlbuhkTIT2021, hwang2021online, sarhangian2018threshold, Na2019TASE, Xu2016, Hao2022TII, JIN2024111545}. Here, Definition \ref{def:generalThresholdPolicy} focuses on the fundamental intuition: how a threshold can effectively constrain and regulate the processing rates on servers.}
}.

{
\begin{remark}
While threshold  policies offer simplicity in implementation, {finding optimal thresholds} for tandem servers with {a common service type} and job-dependent deadlines presents unique challenges.
Existing {works} on threshold policies often assume heterogeneous service at different stages and server-dependent processing time \cite{sarhangian2018threshold}, \cite{Na2019TASE}.
Our model, {on the other hand}, incorporates the sequential processing dependencies to jointly finish workloads of jobs.
This complicates threshold optimization, as decisions at one server directly impact downstream stages.
Furthermore, job-dependent deadlines and exit points introduce additional complexity, requiring the policy to balance workload distribution across servers while ensuring timely completion for each job.
These coupled challenges necessitate a new approach to threshold policy design, which we address next.
\end{remark}
}

\subsection{{Exit-contingent} Threshold Policy}\label{sec:Threshold}
{
For deadline scheduling on tandem servers, we demonstrate the existence of an exit-contingent threshold policy that minimizes the total expected discounted system cost under arbitrary system dynamics {$P$} {over infinite horizon}.
}

Our proposed low-dimensional {exit-contingent} threshold policy is based on {\it job {aggregating}} on each server $n$ with identical {exits}.
{Given} system state $\bm{s}$, we let
\[
\mathcal{K}_{n}^{m}(\bm{s}) \doteq \{i \in \mathcal{K}_{n}(\bm{s}) \mid e^i = m\}
\]
be the set of jobs on server $n$ with the same exit $m$, or $\emptyset$ if no job leaves at exit $m$.
Furthermore, let
\begin{equation}
\mathcal{K}_{n}^{m, \tau }(\bm{s}) \doteq \{i\in \mathcal{K}_{n}^{m}(\bm{s}) \mid \ell_t^i = \tau\}, \;\; \forall \; \tau \in \{1,2, \dots, \bar{\tau}\},
\end{equation}
be the set of jobs with exit $m$ that leaves server $n$ at the timeslot $t + \tau$, where $\bar{\tau}$ is the maximum {sojourn time} {of jobs on any server}.

{
Within each group $\mathcal{K}_{n}^{m, \tau}(\bm{s})$, jobs share identical scheduling flexibility but differ in their remaining workloads, which determines their processing priorities.}
This property facilitates the development of a novel {exit-contingent} scheduling policy below.

\begin{definition}[{Exit-contingent} Threshold Policy]\label{definition_threshold}
An exit-{contingent} threshold vector
$\bm{\mu} (\bm{s}) \doteq \{\mu_{n}^{m, \tau}(\bm{s}) \mid \tau, m, n \}
$
determines processing rates {for job $i$ on server $n$} under {the system} state $\bm{s}$ by:
\begin{equation}\label{eq:EDCT}\begin{aligned}
&\bar{a}_{n}^{i}  =
\begin{cases}
\Lambda_n  & d^i \geq \mu_{n}^{m, \tau}(\bm{s}) + \Lambda_n, \\
d^i - \mu_{n}^{m, \tau}(\bm{s})
& \mu_{n}^{m, \tau}(\bm{s}) \leq d^i < \mu_{n}^{m, \tau}(\bm{s}) + \Lambda_n, \\
0, & d^i < \mu_{n}^{m, \tau}(\bm{s}),
\end{cases}
\end{aligned}\end{equation}
where $\bar{a}_{n}^{i}$ is the threshold-characterized processing {rate} for job $i$ on server $n$.
\end{definition}

{
Definition \ref{definition_threshold} establishes that a job is processed if and only if its remaining workload exceeds the threshold $\mu_{n}^{m, \tau}(\bm{s})$, with the processing rate determined by the difference between the workload and threshold.}

Let $E_n^{m, \tau} \big ( \bm{\mu}(\bm{s}) \big) = \sum_{i \in \mathcal{K}_{n}^{m, \tau}(\bm{s})} \bar{a}_{n}^{i} $ and $E_n^{m, \tau}\big( \pi(\bm{s}) \big)  = \sum_{i \in \mathcal{K}_{n}^{m, \tau}(\bm{s})} {a}_{n}^{i}$
{represent the total resource consumed} within each group $\mathcal{K}_{n}^{m, \tau}(\bm{s})$ under the threshold $\bm{\mu}$ and policy $\pi$, respectively.
We have the following propositions.

\begin{proposition}[Continuity]\label{prop:Continuity}
The total resource consumed $E_n^{m, \tau}\big( \bm{\mu}(\bm{s}) \big) $ is continuous in the exit-contingent threshold $\mu_n^{m, \tau}(\bm{s})$, for each group $\mathcal{K}_{n}^{m, \tau}(\bm{s})$.
\end{proposition}

\begin{proposition}[Monotonicity]\label{prop:Monotonicity}
{The total resource consumed} $E_n^{m, \tau} \big( \bm{\mu}(\bm{s}) \big) $ is monotonically decreasing {with respect to} $\mu_n^{m, \tau}(\bm{s}) \in \big [\min_{i\in\mathcal{K}_{n}^{m, \tau}(\bm{s})} (d^i-\Lambda_n)^+,  \max_{i\in\mathcal{K}_{n}^{m, \tau}(\bm{s})} d^i \big]$.
\end{proposition}

The continuity and monotonicity stated in Propositions \ref{prop:Continuity} and \ref{prop:Monotonicity} follow directly from Eq. \eqref{eq:EDCT}, as a lower threshold results in increased {processing rates}.
{Propositions \ref{prop:Continuity} and \ref{prop:Monotonicity}
demonstrate that the threshold $\bm{\mu}(\bm{s})$ is able to regulate the total resources consumed by each group of jobs.}

\begin{proposition}[Uniqueness]\label{prop:existence}
{For any {policy} $\pi(\bm{s})\in \mathcal{A}(\bm{s})$, }
a unique threshold $\mu_n^{m, \tau}(\bm{s}) \in \big [\min_{i\in\mathcal{K}_{n}^{m, \tau}(\bm{s})} (d^i-\Lambda_n)^+,  \max_{i\in\mathcal{K}_{n}^{m, \tau}(\bm{s})} d^i \big]$ exists such that {the total {consumed} resource within each group $\mathcal{K}_{n}^{m, \tau}(\bm{s})$ under the threshold $\bm{\mu}$ and the policy $\pi$ are equal:}
\begin{equation}\label{eq:chargeEquality}
E_n^{m, \tau} \big( \bm{\mu}(\bm{s}) \big) = E_{n}^{m, \tau}\big (\pi(\bm{s}) \big), \quad \; \forall \; n, m, \tau.
\end{equation}
\end{proposition}

Proposition \ref{prop:existence} is established in Appendix \ref{proof:existence}.
{Proposition \ref{prop:existence} guarantees that for any scheduling policy, there exists a unique {exit-contingent} threshold policy {that yields} identical {total consumed resource} per group $\mathcal{K}_n^{m, \tau}(\bm{s})$.}

\begin{proposition}[Feasibility]\label{prop:feasibility}
Consider {a} threshold-characterized processing rate $\bar{\bm{a}}$ via Eq. \eqref{eq:EDCT} under system state $\bm{s}$. If Eq. \eqref{eq:chargeEquality} holds, then $\bar{\bm{a}}$ is feasible under the system state $\bm{s}$, \emph{i.e.,} $\bar{\bm{a}} \in \mathcal{A}(\bm{s})$.
\end{proposition}

Proposition \ref{prop:feasibility} is a direct result from Eq. \eqref{eq_chargingset}, Proposition \ref{prop:existence} and Eq. \eqref{eq:EDCT}.
Propositions \ref{prop:Monotonicity}-\ref{prop:feasibility} together {imply} {that there exists} a continuous, unique, and feasible threshold $\bm{\mu}$ with bounded dimensionality $NM\bar{\tau}$, resulting in {the} {same} amount of resource consumed per group $\mathcal{K}_n(\bm{s})$ as the original action $\pi(\bm{a}) \in \mathcal{A}(\bm{s})$ under the arbitrary system state $\bm{s}$. {The maximum sojourn $\bar{\tau}$ is bounded by the longest physical traversal time on a single server, and does not increase with the number of servers or the operation horizon.}

\begin{figure}[thpb]
\centering
 \includegraphics[width=0.43\textwidth, angle=0]{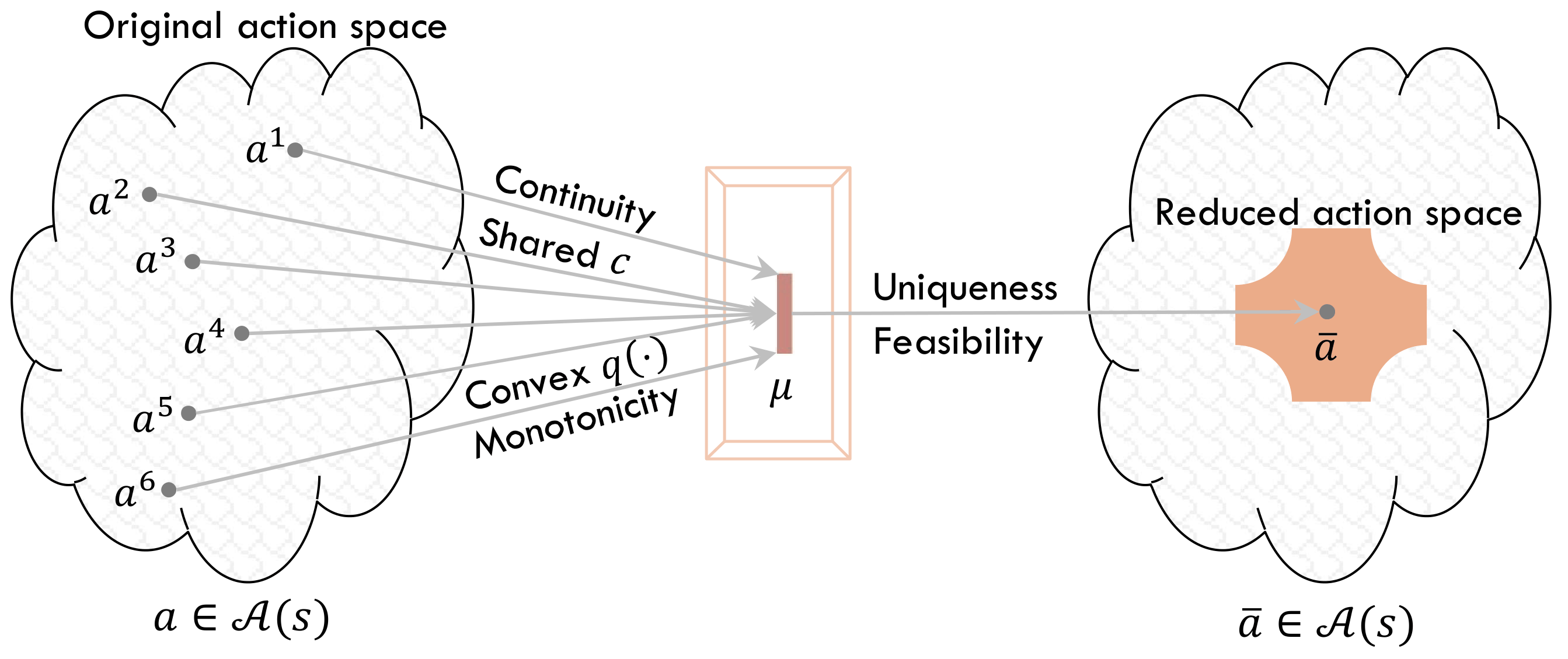}
\caption{{Action-space reduction via the many-to-one mapping.}}
\label{fig:actionSpaceReduce}
\end{figure}

Fig. \ref{fig:actionSpaceReduce} demonstrates how the exit-contingent threshold enables action space reduction through many-to-one mapping.
{
Multiple feasible processing rates $\{\bm{a}^{1}, \bm{a}^{2}, \dots\}$
in the original action space can yield equivalent resource consumption for job groups with identical exits.}
{The aggregation relies on the shared price $c$, which makes the cost depend only on the total processing, and on the convex penalty $q(\cdot)$, under which balanced residual workloads are optimal.}
Propositions \ref{prop:Continuity} and \ref{prop:Monotonicity}
{establish that a unique exit-contingent threshold $\bm{\mu}$ corresponds to these processing rates, determining a feasible action $\bar{\bm{a}}$ through Eq. \eqref{eq:EDCT}.
}
{This shows that the proposed exit-contingent threshold policy effectively consolidates multiple feasible processing rates into a single threshold-characterized action within a reduced action space.}

\begin{remark}
{
Our proposed exit-contingent threshold policy extends beyond existing deadline-differentiated threshold policies \cite{JIN2024111545, Hao2022TII}. While previous approaches focused solely on deadlines in systems with independent or parallel servers, our policy incorporates both the job's exit and its server traversal sequence in tandem systems. This fundamental difference reflects the complex temporal (deadline) and spatial (exit and server sequence) considerations inherent in tandem processing systems.}

\end{remark}

\section{Optimality}\label{sec:MethodOptimality}

{In this section, we establish} the optimality of the exit-contingent threshold policy under arbitrary system dynamics.
 {Definition~\ref{def:majorization} introduces majorization to measure the disorder of workloads. Lemma~\ref{lemma:demandOrder} then shows that the threshold-characterized action yields more evenly distributed workloads, and Theorem~\ref{thm:ValueFunction} further shows that such workloads lead to a lower value function. These results together establish the optimality of the threshold policy in Theorem~\ref{Thm:1}.}

{
Let $\bm{a} \in \mathcal{A}(\bm{s})$ denote an original action and $\bar{\bm{a}}$ its unique threshold-characterized counterpart under system state $\bm{s}$ such that Eq. \eqref{eq:chargeEquality} holds.
}
{When $\bm{a} =\bar{\bm{a}}$, the optimality holds directly}.
In the remaining part of this section, we focus on $\bm{a} \neq \bar{\bm{a}}$, {indicating that jobs have different post-processing workloads under the two distinct processing rates}.

Before {establishing} the optimality of the proposed exit-contingent threshold policy, we introduce {\it majorization} to quantify the degree of disorder in {the} sets of remaining workloads.

\begin{definition} [Majorization \cite{marshall1979inequalities}] \label{def:majorization}
Consider two {workloads} $\bm{d}$ and $\bar{\bm{d}}$ sorted in non-increasing order. We say $\bm{d}$ \textit{majorizes} $\bar{\bm{d}}$, denoted by $\bm{d} \succ \bar{\bm{d}}$, if and only if:
\begin{equation*}
\begin{aligned}
\sum_{k=1}^{K} {d_k} &\geq \sum_{k=1}^{K} {\bar{d}_k}, \; \forall \; 1\leq K \leq I,
\end{aligned}
\end{equation*}
{{where the equality holds} when $K=I$, \ie} $\sum_{i=1}^{I} d_i = \sum_{i=1}^{I} \bar{d}_i$.
\end{definition}

The following lemma shows that the proposed {exit-contingent} threshold policy yields less disordered post-{processing workloads
for each group of jobs $\mathcal{K}_n^{m, \tau}(\bm{s})$}.

\begin{lemma}\label{lemma:demandOrder}
{Under state $\bm{s}$,
the post-processing workloads under the original action $\bm{a}$ majorize those under the threshold-characterized action $\bar{\bm{a}}$:}
\begin{equation}\label{eq:majorizeRelation}
\begin{aligned}
\bm{d} - \bm{a} \succ \bm{d} - \bar{\bm{a}}.
\end{aligned}
\end{equation}
{
Furthermore, for any two jobs $j^{m, \tau}, k^{m, \tau} \in \mathcal{K}_n^{m, \tau}(\bm{s})$ with different post-processing workloads, we have}
\begin{equation}\label{eq:lemmaOrderSpecialCase}
\begin{aligned}
d^{j^{m, \tau}} - & a_n^{j^{m, \tau}}  <  d^{j^{m, \tau}} - \bar{a}_n^{j^{m, \tau}}  \\
& \leq d^{k^{m, \tau}} - \bar{a}_n^{k^{m, \tau}} < d^{k^{m, \tau}} - a_n^{k^{m, \tau}}.
\end{aligned}
\end{equation}
\end{lemma}

The proof of Lemma \ref{lemma:demandOrder} is provided in Appendix \ref{apx:Lemma1}.

{Lemma \ref{lemma:demandOrder} demonstrates the advantage of the threshold-characterized action $\bar{\bm{a}}$.
The exit-contingent threshold mechanism processes jobs within each group $\mathcal{K}_{n}^{m, \tau}(\bm{s})$ toward a shared threshold $\mu_{n}^{m, \tau}(\bm{s})$, achieving a more balanced workload distribution.
As we demonstrate in subsequent analysis, this balanced distribution proves crucial for optimality under convex non-completion penalties.
}

{Building on these insights, we establish the necessary conditions for optimality of the exit-contingent threshold policy.}

\begin{theorem}[Necessary condition]\label{thm:ValueFunction}
{For two states $\bm{s}$ and $\bar{\bm{s}}$ that differ only in their remaining workloads with $\bm{d} \succ \bar{\bm{d}}$, the optimal value function under state $\bm{s}$ is no less than that under state $\bar{\bm{s}}$, \ie}
\begin{equation}\label{eq:ValueOptimality}
V^*({\bm{s}}) \geq V^*(\bar{\bm{s}}).
\end{equation}
\end{theorem}

The proof of Theorem \ref{thm:ValueFunction} is given in Appendix \ref{apx_value}.
The result in Eq. \eqref{eq:ValueOptimality} {shows that
more evenly distributed workloads among jobs with identical exits yield lower value functions, while maintaining equal total resource consumption.
{Under the same total workload,
a more balanced workload incurs a smaller aggregated cost under convex penalties.
Theorem \ref{thm:ValueFunction} serves as a necessary condition for the optimality established in Theorem \ref{Thm:1}.}
}

{Let $\bm{s}'$ and $\bar{\bm{s}}'$ denote the subsequent states under actions $\bm{a}$ and $\bar{\bm{a}}$, respectively. We now establish the optimality of the proposed exit-contingent threshold policy.}

\begin{theorem}[Optimality]\label{Thm:1}
{Under each system state $\bm{s}$},
for {any feasible action} $\bm{a} \in \mathcal{A}(\bm{s})$,
{we can construct a
threshold-characterized action $\bar{\bm{a}} \in \mathcal{A}(\bm{s})$ {such that} Eq. \eqref{eq:chargeEquality} holds, and
}
\begin{equation}\label{eq:Optimality}\begin{aligned}
& r(\bm{s}, {\bm{a}})  + \beta \sum_{\bm{s}'} P_{\bm{s}' \mid \bm{s}, \bm{a}} V^{*} (\bm{s}{'}) \\
\geq \, & r(\bm{s}, \bar{\bm{a}}) + \beta \sum_{\bar{\bm{s}}'} P_{\bar{\bm{s}}' \mid \bm{s}, \bar{\bm{a}}} V^{*} (\bar{\bm{s}}'),  \; \forall \; \bm{s}\in\mathcal{S}.
\end{aligned}\end{equation}
\end{theorem}

The proof of Theorem \ref{Thm:1} is given in Appendix \ref{apx_thm1}.
{Theorem \ref{Thm:1} proves optimality by showing that for any feasible processing rate $\bm{a}$}
(including the optimal action $\bm{a}^*$), the corresponding threshold-characterized action $\bar{\bm{a}}$ (or $\bar{\bm{a}}^*$) yields a value function no greater than that of $\bm{a}$ ($\bm{a}^*$, respectively). This guarantees that the threshold policy achieves at least the same performance as any other feasible policy, including the optimal one.

\begin{remark}{
Both the $c\mu$ rule and our threshold policy exploit a priority structure that is inherent in the optimal policy, but this structure takes different forms.
The $c\mu$ rule ranks job classes by an index formed from the holding cost and the service rate, and serves the class with the largest index.
Our policy instead assigns a targeted threshold to each group of jobs sharing an exit on a tandem server, and serves the jobs whose remaining workload exceeds it, thereby achieving action space reduction by mapping multiple jobs into a single shared threshold. Even with homogeneous parallel servers, our policy does not reduce to the $c\mu$ rule. The threshold acts on the remaining workload of each job within an exit group, so the allocation follows the workload profile rather than a fixed ranking of job classes.
For convex costs, the generalized $c\mu$ rule is asymptotically optimal in heavy traffic \cite{mandelbaum2004scheduling}, whereas our threshold structure is exactly optimal for the tandem deadline problem (Theorem~\ref{Thm:1}).
}\end{remark}

In the following example, we present a simple case study with two tandem servers operating in two timeslots, {demonstrating} that the majorization order of workloads in Lemma \ref{lemma:demandOrder} achieved by the exit-contingent threshold policy is crucial for the optimality results established in Theorem \ref{Thm:1}.

\begin{example}\label{ex:one}
{
Consider a two-server tandem system operating over two timeslots with system parameters $\beta = 1$, $c = 1$, $\Lambda_1 = \Lambda_2 = 1$, $q(x) = x^2$, and $\bar{g}_{1, t} = \bar{g}_{2, t} = 2$.
The initial state $\bm{x}_1 = [(2, 1, 2), (2, 1, 4), (0, 0, 0), (0, 0, 0)]$ represents two jobs at server 1 exiting at server 2, with two additional jobs $\{ (1, 1, 1), (1, 1, 2) \}$ arriving at the end of timeslot 1.}

{
At timeslot 1, for feasible action $\bm{a}_1 = [1, 1, 0, 0]$, the corresponding threshold $\mu_1^{2, 1} = 2$ yields action $\bar{\bm{a}}_1 = [0, 2, 0, 0]$.
While both actions incur {a cost of} 2, they result in different workload distributions: $\bm{d}_1 = [1, 3, 0, 0]$ and $\bar{\bm{d}} = [2, 2, 0, 0]$, satisfying $\bm{d}_1 \succ \bar{\bm{d}}_1$, validating Lemma \ref{lemma:demandOrder}.
The subsequent states are $\bm{x}_2 = [(2, 2, 1), (2, 2, 3), (1, 1, 1), (1, 1, 2)]$ and $\bar{\bm{x}}_2 = [(2, 2, 2), (2, 2, 2), (1, 1, 1), (1, 1, 2)]$.
At timeslot 2, action $\bm{a}_2 = [1, 1, 0.5, 0.5]$ under $\bm{x}_2$ yields terminal workload $\bm{d}_2 = [0, 2, 0.5, 1.5]$ with cost 10.5.
In contrast, thresholds $\mu_2^{2, 1} = \mu_1^{1, 1} = 1$ generate action $\bar{\bm{a}} = [1, 1, 0, 1]$, resulting in $\bar{\bm{d}}_2 = [1, 1, 1, 1]$ with cost 6, thus validating Theorem \ref{Thm:1}.
}

\end{example}

\begin{figure}[thpb]\centering
\includegraphics[width=0.35\textwidth, angle=0]{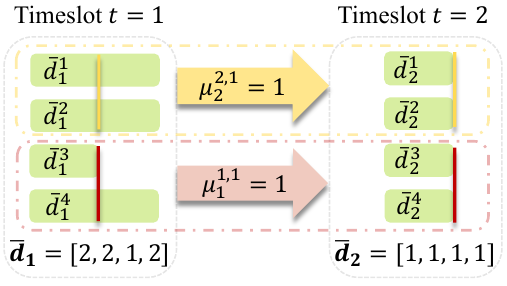}
\caption{Illustration of the threshold-{characterized action generation according to the proposed exit-contingent threshold policy at timeslot 2}.
{The yellow and red bars denote thresholds on workloads in different groups of jobs.}
}\label{fig:Example}
\end{figure}

\section{Online Threshold Learning}\label{sec:learning}
{While the optimal threshold policy is theoretically derived using dynamic programming, the exact system transition probabilities are often unknown in practice. To overcome this, we employ a data-driven learning method.}
In this section, we propose an optimal threshold learning method
based {on} proximal policy optimization (PPO) \cite{schulman2017proximal} that combines the advantages of DRL and optimal {threshold characterization}.
In Section \ref{sec:PpoPreliminary}, we provide some background information on classical PPO.
In Section \ref{sec:ThresholdLearning}, we propose the {Threshold-Structured PPO (TS-PPO)} in Algorithm \ref{Alg}.

\subsection{Preliminaries}\label{sec:PpoPreliminary}
{PPO represents an on-policy DRL approach that employs deep neural networks (DNNs) for optimal policy approximation.
}
It adopts an actor-critic architecture.
{
The actor comprises a policy network $\pi_{\psi} (\bm{a} | \bm{s})$ parameterized by $\psi$.
}
The critic, parameterized by $\phi$, approximates the value function $V_{\phi}(\bm{s})$ under the current policy.

{The advantage of PPO lies in its capability to extract features effectively}
from high-dimensional state space $\mathcal{S}$ using DNNs,
making it suitable for complex control problems \cite{schulman2017proximal}.
However, PPO's performance deteriorates in settings with high-dimensional action space $\mathcal{A}$ \cite{li2021structured}.
Directly applying PPO to large-scale scheduling problems (\eg large $I$ in our model) often results in slow convergence and suboptimal solutions \cite{yang2019sample}.

\subsection{Threshold-Structured PPO (TS-PPO)}\label{sec:ThresholdLearning}
To address the challenges posed by high-dimensional action spaces for PPO, we propose a truncated policy network {enhanced by} exit-contingent threshold structures (cf. Section \ref{sec_threshold}).

{The TS-PPO policy network is defined as:}
\begin{equation}\label{eq:PolicyRepresentation}
\pi_{\psi}(\bm{\mu} \mid \bm{s}) = \mathcal{N} \big ( \bm{\omega}_{\psi}(\bm{s}), \bm{\Sigma}_{\psi}(\bm{s}) \big),
\end{equation}
where $\pi_{\psi}(\bm{\mu} \mid \bm{s})$ represents the truncated policy, $\bm{\mu} \in \mathbb{R}^{NM \bar{\tau}}$ is the threshold vector, and $\mathcal{N}(\bm{\omega}, \bm{\Sigma})$ represents the multivariate Gaussian distribution with mean $\bm{\omega}$ and covariance matrix $\bm{\Sigma}$.
{DNNs determine both the mean $\bm{\omega}_{\psi}(\bm{s})$ and covariance matrix $\bm{\Sigma}_{\psi}(\bm{s})$.\footnote{For simplicity, we assume a diagonal covariance matrix, $\bm{\Sigma}_{\psi}(\bm{s}) = \text{diag}(\bm{\sigma}_{\psi}^2(\bm{s}))$, where $\bm{\sigma}_{\psi}^2(\bm{s})$ is the vector of variances. }}
{Each sampled threshold is clipped to a bounded set, affine-mapped onto the feasible interval of Proposition~\ref{prop:existence}, and capped at the maximum remaining workload. The resulting action via Eq.~\eqref{eq:EDCT} is then feasible by Proposition~\ref{prop:feasibility}.}

The parameter $\psi$ of TS-PPO is updated by minimizing the clipped surrogate objective:
\begin{equation*}\label{eq_policy_surrogate}
L(\psi) =  {\mathbb{E}}_t \Big [\min \big( \rho(\psi)\hat{A}_t, \text{clip}[\rho (\psi ), 1-\epsilon, 1+\epsilon]\hat{A}_t \big) \Big],
\end{equation*}
where the policy ratio
$\rho(\psi) = { \pi_{\psi}\big( \bm{\mu} | \bm{s} \big)}
/ {\pi_{\psi_{old}}\big( \bm{\mu} | \bm{s} \big)},$
where $\text{clip}(x, a, b)$ clips $x$ to the interval $[a, b]$, $\hat{A}_t$ is the estimated advantage function, and $\epsilon$ is a hyper-parameter controlling the clipping range.
{To enhance learning stability and speed, we employ the generalized advantage estimator} (GAE) in \cite{schulman2015high}:
$\hat{A}_t = \sum_{\tau = 0}^{T - t}  \eta^{\tau} \delta_{t+\tau}, $
where $ \delta_t = {r}(\bm{s}_{t}, \bm{a}_{t}) + V_{\phi}(\bm{s}_{t+1}) - V_{\phi}(\bm{s}_{t})$ is the temporal difference, and $\eta \in[0, 1]$ is the GAE discount factor.
Policy parameters {in the TS-PPO} are updated via gradient descent:
\begin{equation}\label{eq:PolicyUpdate}
\begin{aligned}
\psi &\leftarrow  \arg\min_{\psi} \frac{1}{|\mathcal{B}|} \sum_{(\bm{s}, \bar{\bm{a}}, r, \bm{s}') \in \mathcal{B}}  L^A(\psi),
\end{aligned}
\end{equation}
where $\mathcal{B}$ {denotes} the  mini-batch set of samples $(\bm{s}, \bar{\bm{a}}, r, \bm{s}')$.

Following the actor-critic framework of classical PPO, we employ a critic network {in the TS-PPO} that takes both the state $\bm{s}$ and the threshold-characterized action $\bar{\bm{a}}$ as the input.
The critic's parameters $\phi$ are updated by minimizing the following regression loss:
\begin{equation*}\label{eq_loss_vf}
H(\phi) = \mathbb{E}_t  \Big [ \big (V_{\phi}(\bm{s}_t) - \sum\nolimits_{k = t}^{\infty}  \beta^k {r}(\bm{s}_k, \bar{\bm{a}}_k) \big )^2 \Big ].
\end{equation*}
The update rule for the critic network is given by:
\begin{equation}\label{eq:valueUpdate}
\phi \leftarrow \arg\min_{\phi} \frac{1}{|\mathcal{B}|} \sum_{\bm{s} \in \mathcal{B}} H(\phi).
\end{equation}

\begin{algorithm}\caption{{TS-PPO}}\label{Alg}
\begin{flushleft}
\textbf{Input}: $\bm{s}_0$, $I$, $M$, $N$, $\bar{\tau}$, $c$, $\beta$, $\{\Lambda_n\}$\\
\textbf{Output}: threshold $\bm{\mu}$, threshold-characterized action $\bar{\bm{a}} $ \\
\end{flushleft}
\begin{algorithmic}[1]
\State {Initialize parameters $\psi$ and $\phi$ of DNNs}
\State{Initialize sampling policy $\pi_{\psi_{old}} = \pi_{\psi}$}
\For {each training epoch}
\For {$\text{each iteration } k = 0, 1, 2, \dots, K$}
\State {Initialize an empty sample buffer $\mathcal{B}_k \leftarrow \emptyset$}
\For {$\text{each transition step } t = 0, 1, 2, \dots, T $}
\State{Sample thresholds from policy $\pi_{\psi_{old}}$:
\State ${\bm{\mu}}_t \sim \mathcal{N}(\bm{\omega}_{\psi_{old}}, \bm{\Sigma}_{\psi_{old}})$}
\State{Obtain threshold-characterized action $\bar{\bm{a}}_t$ by Eq. \eqref{eq:EDCT}} {using the} threshold ${\bm{\mu}}_t$
\State  {Apply $\bar{\bm{a}}_t$ and record state-action-reward pairs:  $\mathcal{B}_k \leftarrow \mathcal{B}_k \cup \{\bm{s}_t, \bar{\bm{a}}_t, r_t, \bm{s}_{t+1}\}$}
\EndFor
\EndFor
\State Merge all mini-batches $\mathcal{B} = \cup_{k=1}^K \mathcal{B}_k$
\State Update $\psi$ by Eq. \eqref{eq:PolicyUpdate}, and $\phi$ by Eq. \eqref{eq:valueUpdate}.
\State {Update policy $\pi_{\psi_{old}} \leftarrow \pi_{\psi}$ }
\EndFor
\end{algorithmic}
\end{algorithm}

{Algorithm \ref{Alg} summarizes the TS-PPO {approach}.}
For each timeslot $t$, the policy network generates {a} threshold $\bm{\mu}$, which is transformed into threshold-characterized processing rates $\bar{\bm{a}}$ by Eq. \eqref{eq:EDCT}.
In each training epoch, we {run the} current actor in multiple iterations to generate samples of state-action-reward {pairs} in the buffer $\mathcal{B}$.
{Using these trajectories, we compute the loss function} and surrogate objective with the critic and update network parameters through gradient descent as in Eqs. \eqref{eq:PolicyUpdate} and \eqref{eq:valueUpdate}.

{Unlike classical PPO policies where output dimension scales with job numbers, our parameterized policy $\pi_{\psi}(\bm{\mu} \mid \bm{s})$ maintains a bounded output dimension $NM \bar{\tau}$, with the threshold vector $\bm{\mu}$ transformed into threshold-characterized action $\bar{\bm{a}}$ via closed-form Eq. \eqref{eq:EDCT}. These threshold structures, proven optimal in Section \ref{sec:MethodOptimality}, effectively mitigate the curse of dimensionality in large-scale tandem systems.
}

\section{Numerical Results}\label{sec:Simulation}
{This section evaluates the performance of the proposed method against multiple benchmarks.}
We first describe the experimental setup in Section \ref{sec_exp_setup}.
{In Sections VI-B and VI-C, we present}
numerical results for case studies with 100 and 1000 jobs.

\subsection{Experiment Setup}\label{sec_exp_setup}
{The experimental setup consists of a three-server tandem processing system}.
The total operation horizon $T = 48$, with each time-slot {lasting for} 30 minutes.
The resource price is fixed at $0.05$, and the non-completion penalty is $q(x) = 0.1x^2$.
Job workload data is from CalTech \cite{lee_acndata_2019},
arrival data is from Indiana Department of Transportation \cite{IndianaDoT2022}, and resource data is from California ISO \cite{CAISO}.

{The proposed TS-PPO method is evaluated against five benchmark algorithms:}
{first come, first-served} (FCFS) policy \cite{hillier2015introduction},
earliest deadline first (EDF) policy \cite{liu1973scheduling},
least laxity first  (LLF) policy \cite{Dertouzos1974ControlRT},
model predictive control (MPC) \cite{camacho2007constrained},
and standard PPO \cite{schulman2017proximal}.
{The ``Offline'' rows in Tables~\ref{tab_33days} and \ref{tab_33days2} report the full-information offline optimum as a lower bound.}

{
Both the actor and the critic are fully-connected networks with two hidden layers of $32$ units and $\tanh$ activation functions. The hyperparameters are: learning rate $3\times 10^{-4}$, mini-batch size $64$, rollout length $2048$, $10$ epochs per update, and clip range $\epsilon=0.2$. The MPC benchmark is implemented in CVXPY with the MOSEK solver, and its prediction horizon $W_p = 24$ is selected by a sensitivity study.
}

\subsection{Case Study: 100 jobs}\label{sim_case_1}
\begin{figure}[!t]\centering
\subfloat[Underload case.]{
\includegraphics[width=3.5in, height = 1.75in]
{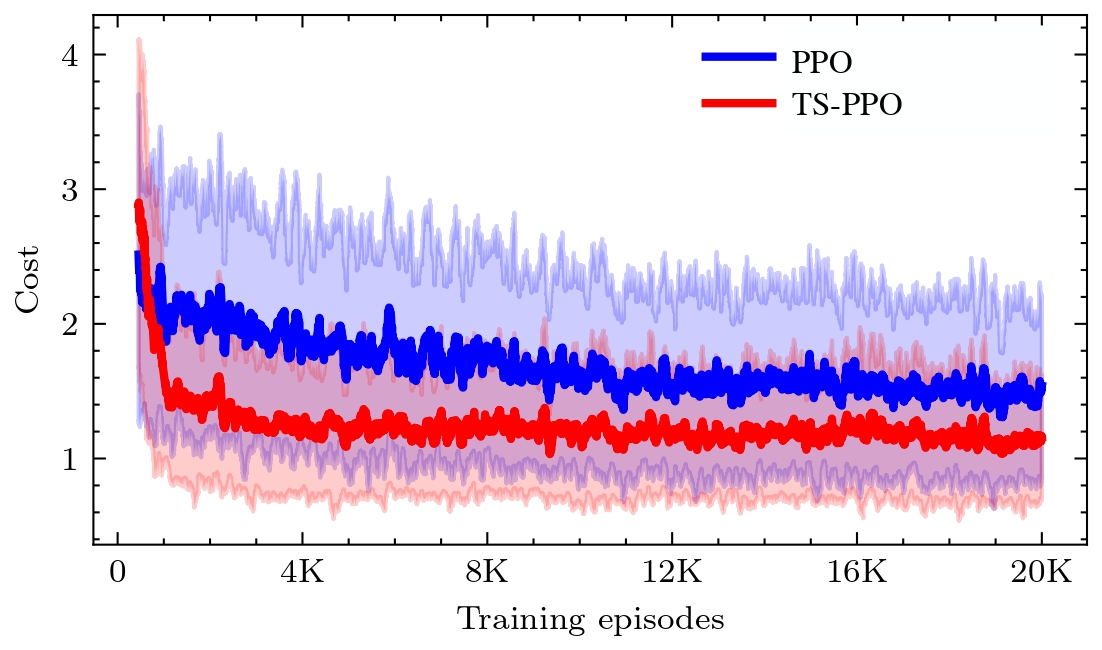}\label{fig_learning_100light}}
\\
\subfloat[Overload case.]{
\includegraphics[width=3.5in, height = 1.75in]
{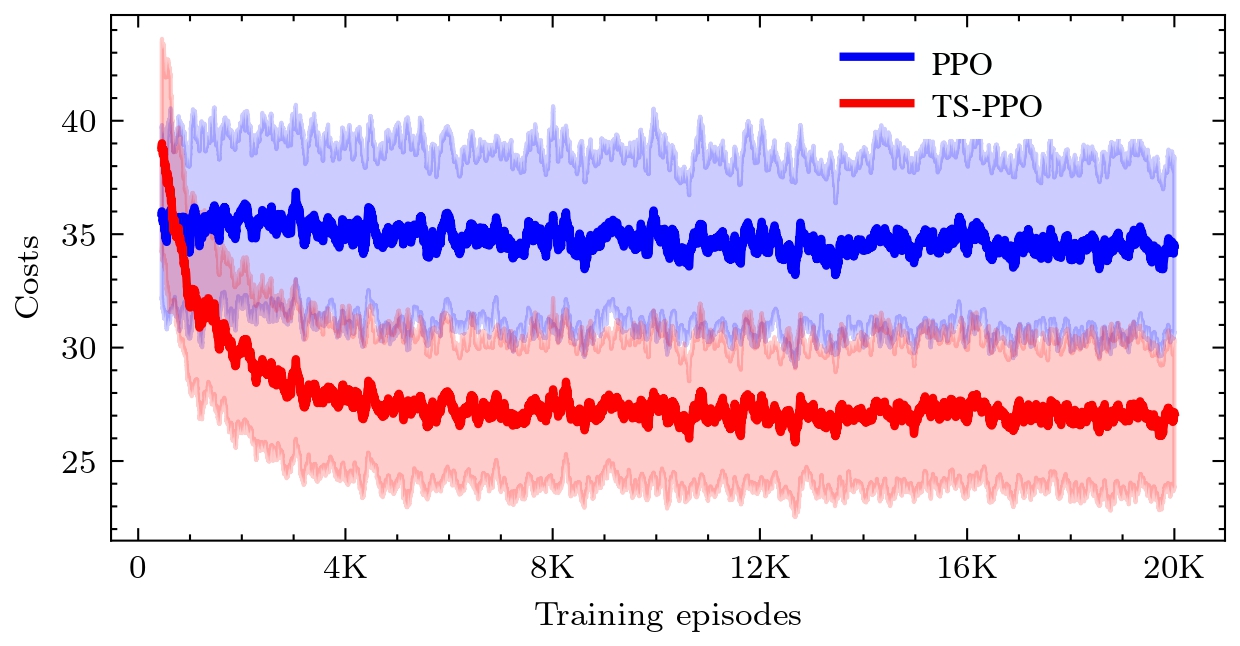}\label{fig_learning_100heavy}}
\caption{Learning curves with 100 jobs.}\label{fig_learning_100}
\end{figure}

Figures \ref{fig_learning_100light} and \ref{fig_learning_100heavy} illustrate the training curves under light and heavy traffic conditions, respectively.
{TS-PPO demonstrates superior learning performance and accelerated convergence, attributed to its reduced action dimensionality by the exit-contingent threshold policy}.

{Table 1 summarizes the comparative performance across all evaluated algorithms.}
The proposed {TS-PPO} method achieves a $4.7-15.1\%$ cost reduction, compared to multiple benchmarks.
Furthermore, {TS-PPO} exhibits a significant computational advantage, requiring an average optimization time of 0.7 seconds, compared to 1.3 minutes for the MPC approach on a PC with Intel Xeon W3495X CPU.

\begin{table}[tbp]
\renewcommand{\arraystretch}{1.1}
\centering
\caption{Testing Performance with 100 jobs.}
\label{tab_33days}
\begin{tabular}{c | cc }\hline
\multirow{2}{*}{Algorithms} & \multicolumn{2}{c}{Average cost (\$)}
\\ \cline{2-3}
& underload case            & overload case                        \\ \hline
Offline   &$0.45 \pm 0.23$    &$14.84 \pm 2.30$        \\
{TS-PPO}   &${\bf 1.01\pm 0.23}$    &${\bf 31.67 \pm 3.18}$        \\
PPO             & $1.06 \pm 0.24$         &$38.44 \pm 3.29$         \\
{MPC}             & {$1.04 \pm 0.12$}      & {$36.03 \pm 2.82$}           \\
EDF               & $1.07 \pm 0.25$      & $51.54 \pm 6.75$         \\
LLF               & $1.07 \pm 0.25$       & $45.42 \pm 4.54$       \\
{FCFS}               & $1.07 \pm 0.25$     & $69.22 \pm 6.55$    \\
\hline\end{tabular}\end{table}

\subsection{Case Study: 1000 jobs}\label{sim_case_2}
\begin{figure}[!t]\centering
\subfloat[Underload case.]{
\includegraphics[width=3.5in, height = 1.75in]
{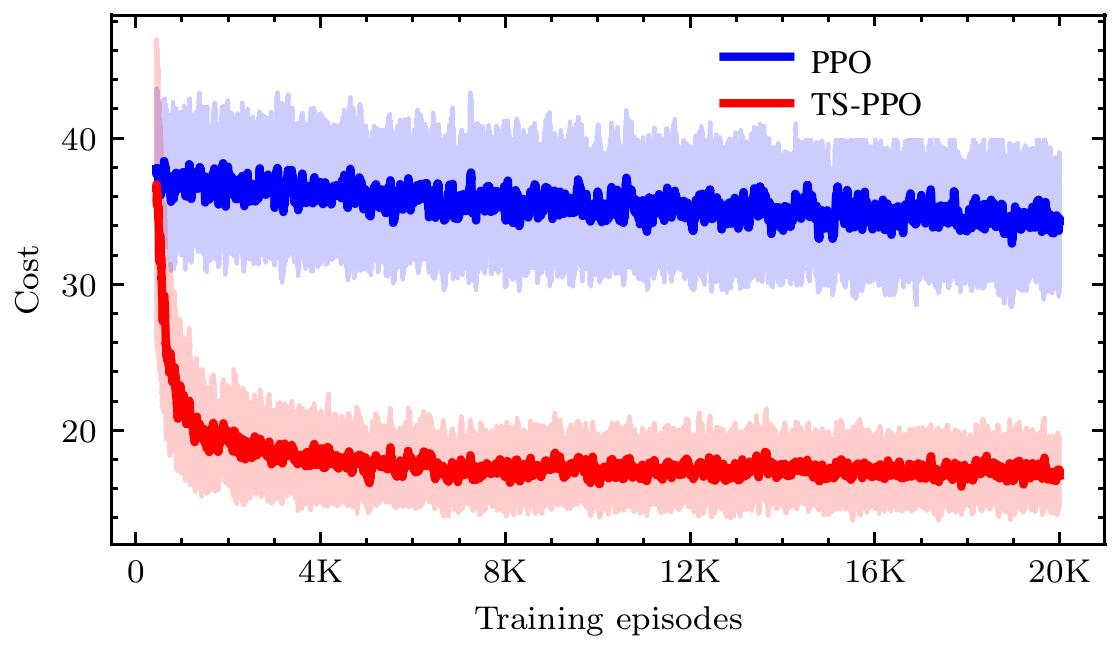}\label{fig_learning_a1}}
\\
\subfloat[Overload case.]{
\includegraphics[width=3.5in, height = 1.75in]
{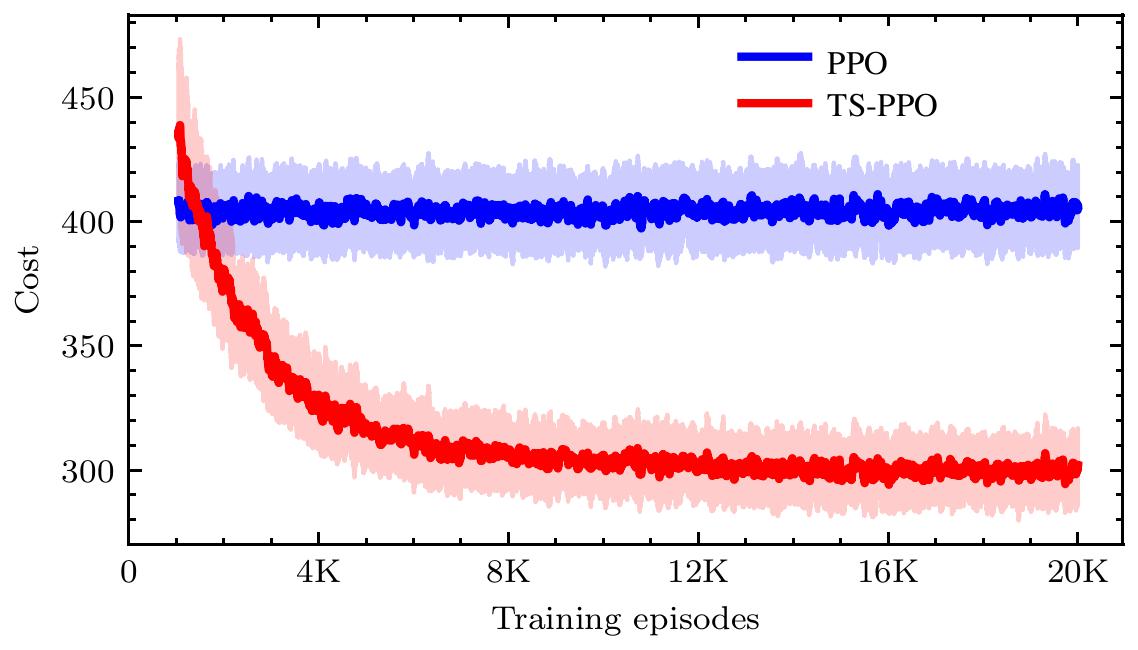}\label{fig_learning_a2}}
\caption{Learning curves with 1000 jobs.} \label{fig_learning_station_big}
\end{figure}

The proposed {TS-PPO} demonstrates faster learning and better performance compared to standard PPO under both light and heavy traffic loads (Figs. \ref{fig_learning_a1} and \ref{fig_learning_a2}, respectively). We note that
standard PPO's performance degrades significantly as the number of jobs increases from 100 to 1000 jobs.
{
The performance degradation stems from the escalating dimensionality of the action space, which substantially complicates the learning process and significantly increases the likelihood of converging to suboptimal local minima.
}

\begin{table}[tbp]
\renewcommand{\arraystretch}{1.0}\centering
\caption{Testing performance with 1000 jobs.}
\label{tab_33days2}
\begin{tabular}{c|cc}\hline
\multirow{2}{*}{Algorithms} & \multicolumn{2}{c}{Average Cost (\$)} \\ \cline{2-3}
& underload case           & overload case            \\ \hline
Offline &$11.70 \pm 2.12 $    &$168.52\pm 3.94$                 \\
{TS-PPO}   & ${\bf 13.49 \pm 1.56} $  &${\bf 338.85 \pm 7.62}$    \\
PPO             & $15.90 \pm 1.74$         &$427.92 \pm 8.80 $                   \\
{MPC}             & {$16.85 \pm 2.18$}      & {$401.62 \pm 12.30$}                   \\
EDF              & $17.82 \pm 3.21$      & $589.92 \pm 22.63$                  \\
LLF               & $17.87 \pm 2.84$       & $489.69 \pm 8.65$                  \\
{FCFS}  & $17.83 \pm 2.08$     & $711.88 \pm 10.90$               \\\hline
\end{tabular}
\end{table}

\begin{figure}[!t]\centering
\subfloat[Incompletion ratio of jobs.]{
\includegraphics[width=3in, height=1.7142in]
{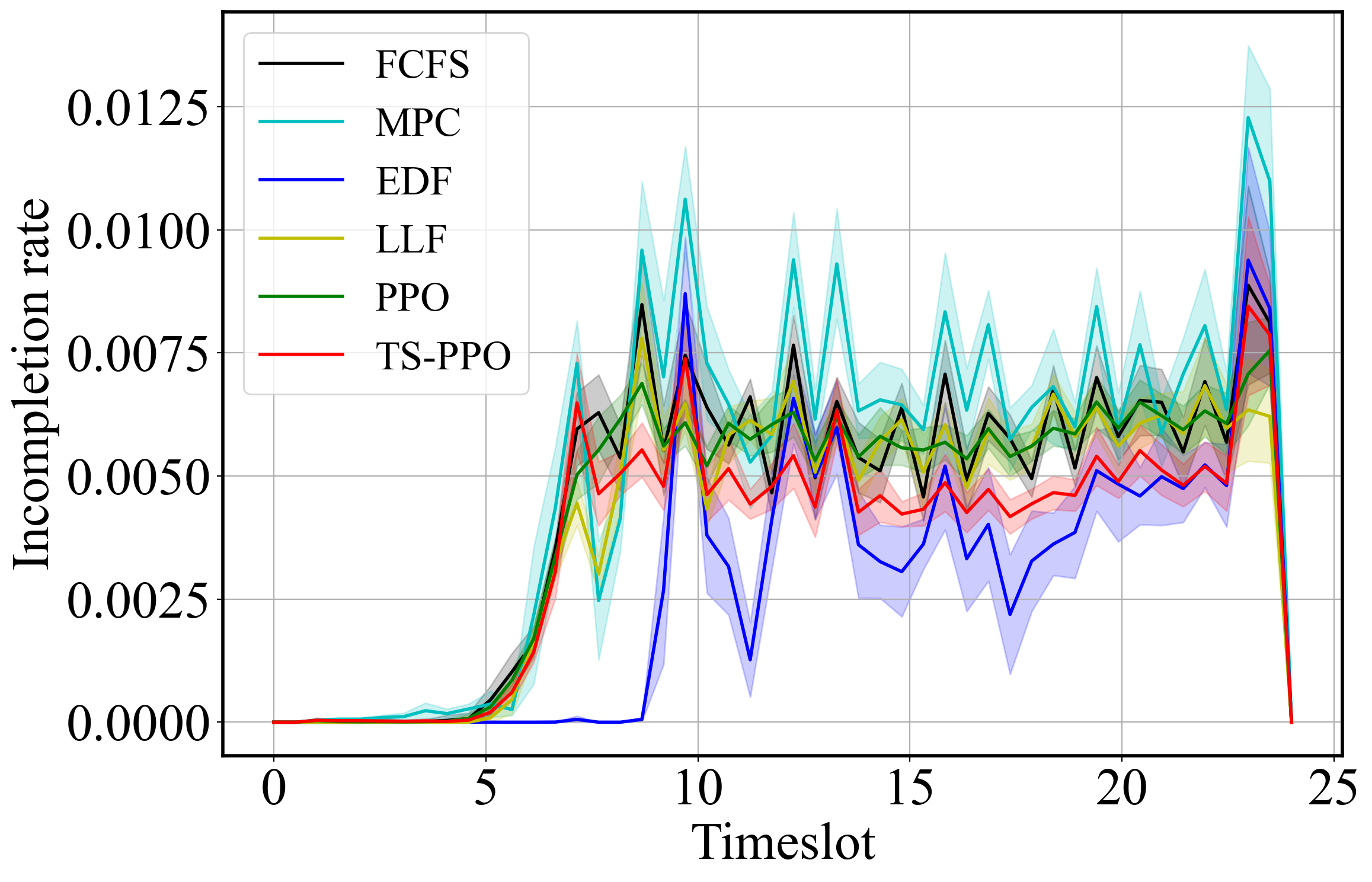}\label{fig_test_bigLightRenewable}}
\\
\subfloat[Total accumulated unfinished workloads.]{
\includegraphics[width=3in, height=1.7142in]
{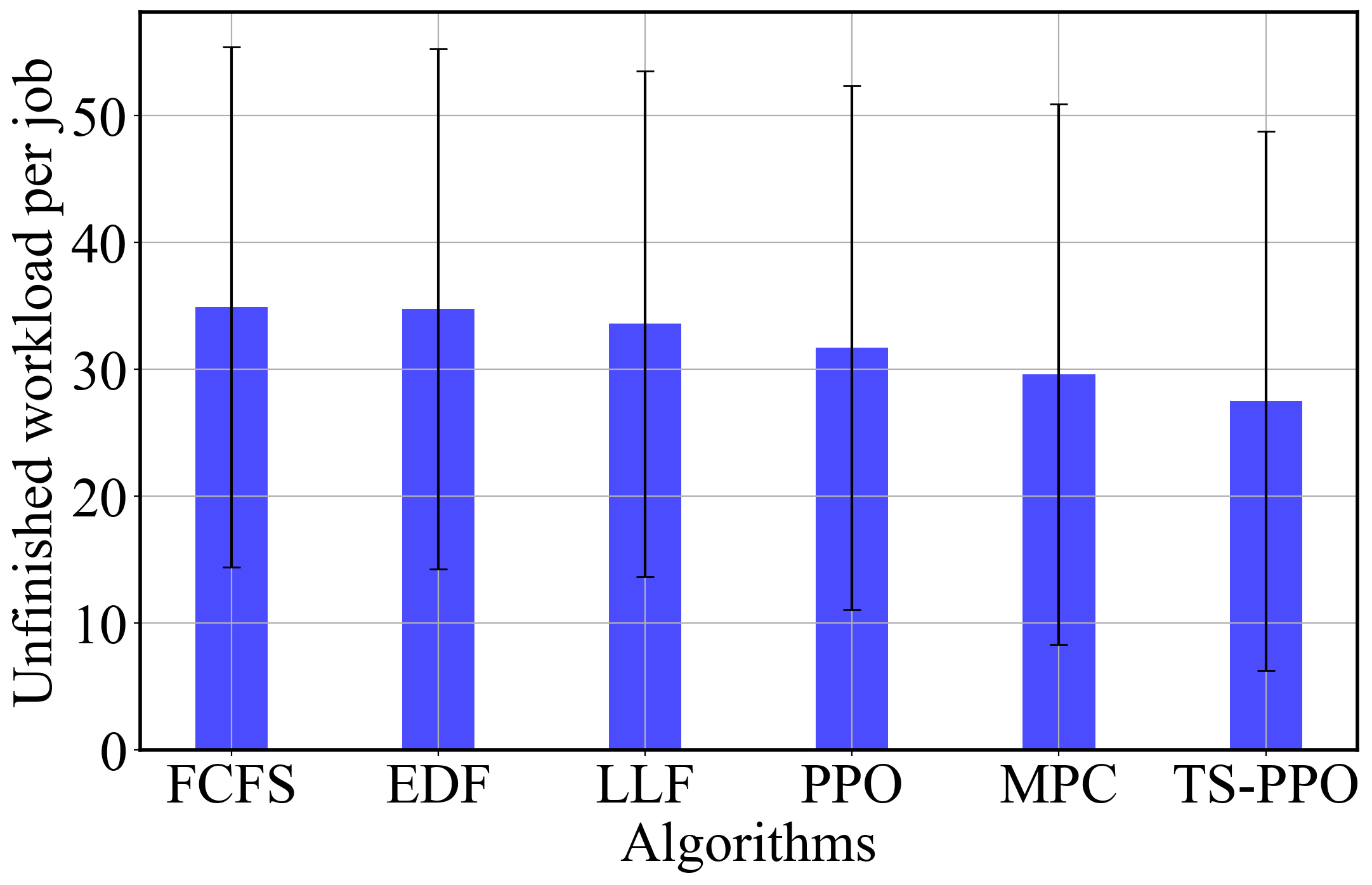}\label{fig_test_bigLightUnfinished}}
\caption{Testing results with 1000 jobs under heavy traffic scenario.}\label{figure_testBigHeavy}
\end{figure}

{The proposed method demonstrates cost reduction ranging from $15.2-28.4\%$ under light traffic conditions and $18.52-52.4\%$ under heavy traffic conditions (cf. Table \ref{tab_33days2})}.
This is due to minimizing uncompleted {workload}s (as in Fig. \ref{figure_testBigHeavy}).
{For the 1000-job scenario, the proposed TS-PPO approach executes in 3.1 seconds, whereas MPC requires 16.2 minutes for completion.}

{\subsection{Sensitivity to the Non-completion Penalty}\label{sim_sensitivity}
We train and evaluate TS-PPO under quadratic penalties $q(x)=\alpha x^{2}$ with $\alpha \in \{0.1, 0.2, 0.5, 1\}$ and a linear penalty $q(x)=0.1x$, in the overload case with $100$ jobs. As the penalty grows heavier, the learned policy completes more demand, with the unfinished demand falling from $8.0\%$ to $4.9\%$. The exit-contingent threshold policy remains effective across both the coefficient and the form of the penalty (Table~\ref{tab_penalty}).}

\begin{table}[tbp]
\renewcommand{\arraystretch}{1.1}\centering
\caption{{Sensitivity to the non-completion penalty (overload, $100$ jobs).}}
\label{tab_penalty}
{\begin{tabular}{l | cccc | c}\hline
Penalty $q(x)$ & $0.1x^2$ & $0.2x^2$ & $0.5x^2$ & $x^2$ & $0.1x$ \\ \hline
Unfinished demand (\%) & $8.0$ & $7.4$ & $5.2$ & $4.9$ & $9.8$ \\ \hline
\end{tabular}}
\end{table}

{\subsection{Optimum}\label{sim_exact}}

{
We add a small instance that dynamic programming solves in full: two tandem servers with traversal times $2$ and $2$, capacities $g_1 = 3$ and $g_2 = 2$, two exits, $\Lambda_n = 1$, $c = 1$, $q(x) = x^2$, integer workloads in $[0, 3]$, $I = 10$, and $T = 12$.
Restricting the action space to the threshold actions of Eq. \eqref{eq:EDCT} attains the exact optimum, which confirms Theorem \ref{Thm:1} numerically.
}

\begin{table}[tbp]
\renewcommand{\arraystretch}{1.1}\centering
\caption{{Expected cost on a small instance solved by exact dynamic programming.}}
\label{tab_exact}
{\begin{tabular}{l | c}\hline
Method & Expected cost \\ \hline
Exact DP, full action space                            & $105.89$ \\
Exact DP, threshold actions [cf. Eq. \eqref{eq:EDCT}]  & $105.89$ \\
{\bf TS-PPO}                                           & $\bf 105.89$ \\
LLF                                                    & $110.00$ \\
EDF                                                    & $120.33$ \\
FCFS                                                   & $144.11$ \\
\hline\end{tabular}}
\end{table}

\section{Conclusion}\label{sec_conclusion}
This paper {focuses on} deadline scheduling in a tandem processing system, aiming to minimize {the system} cost while ensuring timely job completion at {the respective exits}.
{We prove the optimality of an exit-contingent threshold policy that reduces action space complexity through strategic job grouping based on exit information. The proposed policy applies unified thresholds within each group, achieving computational efficiency without compromising scheduling performance}.
{To address uncertainties in job arrivals, workloads, and server capacities, we develop a threshold-structured PPO method for learning optimal thresholds. }
Our numerical results demonstrate substantial cost reductions compared to benchmark algorithms across various load scenarios.
{Future research directions} include exploring extensions to more complex multi-server systems with stochastic deadlines.

\appendices
\section{Proof of Proposition \ref{prop:existence}}\label{proof:existence}
{
Consider an original action $\bm{a}$ and its corresponding threshold-characterized action $\bar{\bm{a}}$ under state $\bm{s}$.
From Eq. \eqref{eq:EDCT}, both actions result in equivalent total resource consumption (cf. Eq. \eqref{eq:chargeEquality}), which is bounded as follows:
}
\begin{equation}\label{eq:range1}
0 \leq E_n^{m, \tau}(\bm{\mu}(\bm{s})) = E_n^{m, \tau}({\pi}(\bm{s}))   \leq
\sum_{i \in \mathcal{K}_n^{m, \tau}(\boldsymbol{s})} \min(d^i, \Lambda_n).
\end{equation}

{For each combination of server $n$, exit $m$, and time $\tau$, there exists a bijective mapping between the total resource consumption $E_n^{m, \tau}(\pi(\bm{s}))$ and the threshold $\mu_n^{m, \tau}$ within its feasible range:
\begin{equation*}
\begin{aligned}
& \mu_n^{m, \tau} \in  \Big [\min \big ( (d^i-\Lambda_n)^+, i\in\mathcal{K}_{n}^{m, \tau}(\boldsymbol{s}) \big ),  \\
& \qquad \qquad \qquad \max \big (d^{i}, i\in\mathcal{K}_{n}^{m, \tau}(\boldsymbol{s}) \big ) \Big].
\end{aligned}
\end{equation*}
This bijective relationship establishes the uniqueness claim in Proposition \ref{prop:existence}.
}

\section{Proof of Lemma \ref{lemma:demandOrder}}\label{apx:Lemma1}
{
The proof of Lemma \ref{lemma:demandOrder} focuses on a single job group $\mathcal{K}_n^{m, \tau}(\bm{s})$, as the threshold policy (cf. Eq. \eqref{eq:EDCT}) ensures scheduling independence among groups.
This analysis generalizes to all groups without loss of generality.
}

{First, we partition jobs based on their post-processing workloads under actions $\bm{a}$ and $\bar{\bm{a}}$:}
\begin{equation}\label{eq:demandSetHigh}
\mathcal{B}_{n, <}^{m, \tau}(\bm{s}) \doteq \{ i \in \mathcal{K}_{n}^{m, \tau}(\bm{s})  \mid d^i - a_n^i < d^i - \bar{a}_{n}^{i}\},
\end{equation}
\begin{equation}\label{eq:demandSetLow}
\mathcal{B}_{n, >}^{m, \tau}(\bm{s}) \doteq \{ i \in \mathcal{K}_{n}^{m, \tau}(\bm{s})  \mid d^i - a_n^i > d^i - \bar{a}_{n}^{i}\}.
\end{equation}
{Let $\mathcal{B}_{n}^{m, \tau}(\bm{s})$ denote their union. From Proposition \ref{prop:existence}, the total consumed resource remains equal under the two actions:}
\begin{equation}\label{eq:SetDiffDemand}
\begin{aligned}
&\sum_{i \in \mathcal{B}_{n, <}^{m, \tau}(\bm{s})} (d^i - a_n^i) + \sum_{i \in \mathcal{B}_{n, >}^{m, \tau}(\bm{s})} (d^i - a_n^i) \\
= & \sum_{i \in \mathcal{B}_{n, <}^{m, \tau}(\bm{s})} (d^i - \bar{a}_{n}^{i}) + \sum_{i \in \mathcal{B}_{n, >}^{m, \tau}(\bm{s})} (d^i - \bar{a}_{n}^{i}).
\end{aligned}
\end{equation}

{We proceed to prove Eq. \eqref{eq:majorizeRelation} in two steps, from which Eq. \eqref{eq:lemmaOrderSpecialCase} follows as a special case.}

\textbf{Step 1}: {We establish the ordering relationship:}
\begin{equation}\label{eq_lemma_order_multiple}
\begin{aligned}
 &\max_{i \in \mathcal{B}_{n, <}^{m, \tau}(\bm{s})} (d^i - a_n^i) < \max_{i \in \mathcal{B}_{i, <}^{m, \tau}(\bm{s})} (d^i - \bar{a}_n^{i}) \\
\leq  &  \min_{i \in \mathcal{B}_{n, >}^{m, \tau}(\bm{s})} (d^i - \bar{a}_n^{i}) < \min_{i \in \mathcal{B}_{n, >}^{m, \tau}(\bm{s})} (d^i - a_n^i), \; \forall \; \mathcal{K}_n^{m, \tau}(\bm{s}).
\end{aligned}
\end{equation}
The first and last inequalities follow from definitions \eqref{eq:demandSetHigh} and \eqref{eq:demandSetLow}.
We prove the middle inequality by contradiction.

Suppose $\min_{i \in \mathcal{B}_{n, >}^{m, \tau}(\bm{s})} (d^i - \bar{a}_n^{i}) < \mu_n^{m, \tau}(\bm{s})$.
By Eq. \eqref{eq:EDCT}, {this implies} $\bar{a}_n^{i} = 0$ for all $i \in \mathcal{B}_{n, >}^{m, \tau}(\bm{s})$, {leading to} $a_n^i < 0$ by Eq. \eqref{eq:demandSetLow}. {This contradicts $\bm{a} \in \mathcal{A}(\bm{s})$}.

{A similar contradiction arises from assuming} $\max_{i \in \mathcal{B}_{i, <}^{m, \tau}(\bm{s})}(d^i - \bar{a}_n^{i}) > \mu_n^{m, \tau}(\bm{s})$.
Therefore, we have
\[
\max_{i \in \mathcal{B}_{i, <}^{m, \tau}(\bm{s})} (d^i - \bar{a}_n^{i})  \leq  \mu_n^{m, \tau}(\bm{s}) \leq  \min_{i \in \mathcal{B}_{n, >}^{m, \tau}(\bm{s})} (d^i - \bar{a}_n^{i}),
\]
which establishes the middle inequality in Eq. \eqref{eq_lemma_order_multiple}.

\textbf{Step 2:}
{We establish that the post-processing workloads under the original action majorize those under the threshold-characterized action, \ie}
\begin{equation}\label{eq:RstStp2}
\{d^i - a_n^i \}_{i \in \mathcal{B}_{n}^{m, \tau}(\bm{s})} \succ \{d^i - \bar{a}_n^{i} \}_{i \in \mathcal{B}_{n}^{m, \tau}(\bm{s})}.
\end{equation}

Let $(d^i - a_n^i)^{[k]}$ and $(d^i - \bar{a}_n^{i})^{[k]}$ be the $k_{\text{th}}$ largest elements in {their} respective sets from
Eq. \eqref{eq:RstStp2}.
By Eqs. \eqref{eq:demandSetHigh}, \eqref{eq:demandSetLow} and \eqref{eq_lemma_order_multiple},  we have
\begin{equation}\label{eq_majorize_sda}
\begin{aligned}
&\sum_{k = 1}^K (d^i - a_n^i)^{[k]} \geq \sum_{k = 1}^K (d^i - \bar{a}_n^{i})^{[k]},\; \forall\; 1\leq K\leq | \mathcal{B}_{n}^{m, \tau}(\bm{s}) |.
\end{aligned}
\end{equation}
{The equality in \eqref{eq_majorize_sda} holds when $K=| \mathcal{B}_{n}^{m, \tau}(\bm{s}) | $, as demonstrated by Eq. \eqref{eq:SetDiffDemand}.
According to Definition \ref{def:majorization}, Eq. \eqref{eq:RstStp2} holds.}

{Furthermore, since post-processing workloads are identical under both actions for jobs outside $ \mathcal{B}_{n}^{m, \tau}(\bm{s})$, Eq. \eqref{eq:RstStp2}
establishes the majorization relationship in Eq. \eqref{eq:majorizeRelation}.
This completes the proof of Lemma \ref{lemma:demandOrder}.}

\section{Proof of Theorem \ref{thm:ValueFunction}}\label{apx_value}
{The proof of Theorem \ref{thm:ValueFunction} considers the set $\mathcal{B}_n^{m, \tau}(\bm{s})$, which comprises jobs within group $\mathcal{K}_n^{m, \tau}({\bm{s}})$ that exhibit different post-processing workloads under the original action $\bm{a}$ and the threshold-characterized action $\bar{\bm{a}}$.
We establish Eq. \eqref{eq:ValueOptimality} by examining two cases.}

Appendix \ref{apx:thm1A} establishes Eq. \eqref{eq:ValueOptimality} for {the case where each group contains at most two jobs with different remaining workloads} (\ie $| \mathcal{B}_n^{m, \tau}(\bm{s}) |  \leq 2$ for all $\mathcal{K}_n^{m, \tau}({\bm{s}})$).
In Appendix \ref{apx:thm1B}, {we extend the proof to the case where some groups contain more than two jobs with different remaining workloads}
(\ie $|  \mathcal{B}_n^{m, \tau}(\bm{s}) |  > 2$ for some $\mathcal{K}_n^{m, \tau}({\bm{s}})$).
{As the two cases encompass all possible scenarios, the completion of both proofs establishes Eq. \eqref{eq:ValueOptimality} in general.}

\subsection{$| \mathcal{B}_n^{m, \tau}(\bm{s}) |  \leq 2, \; \forall \; \mathcal{K}_n^{m, \tau}({\bm{s}})$}\label{apx:thm1A}
{
This subsection addresses the case where at most two jobs per group have different remaining workloads.
When fewer than two jobs have different workloads, the proof is straightforward as $\bm{a}=\bar{\bm{a}}$ directly implies Eq. \eqref{eq:ValueOptimality}.
We therefore concentrate on the case where exactly two jobs per group differ in their remaining workloads, \ie $\mid \bm{d}_n^{m, \tau} \setminus \bar{\bm{d}}_n^{m, \tau} \mid = 2$ for all $\mathcal{K}_n^{m, \tau}({\bm{s}})$.
}

{The following lemma establishes a key property for constructing equivalent feasible actions between states with
workload differences.}

\begin{lemma}\label{lemma:ActionConstruction}
{For two states $\bm{s}$ and $\bar{\bm{s}}$ that differ only in the remaining workloads of two jobs ($j_n^{m, \tau}$ and $k_n^{m, \tau}$)}
within each group $\mathcal{K}_n^{m, \tau}(\bm{s})$,
such that the remaining demand satisfy:
\begin{equation}\label{eq:Thm1ProofCase1}
d^{j_n^{m, \tau}} < \bar{d}^{j_n^{m, \tau}} \leq \bar{d}^{k_n^{m, \tau}} < {d}^{k_n^{m, \tau}},
\end{equation}
and the total remaining workloads are equal:
\begin{equation}\label{eq:Thm1ProofCase2}
\sum_{i \in \mathcal{K}_n^{m, \tau}(\bm{s})} d^i = \sum_{i \in \mathcal{K}_n^{m, \tau}(\bar{\bm{s}})} \bar{d}^i,
\end{equation}
there exists a feasible action $\bar{\bm{a}}\in \mathcal{A}(\bar{\bm{s}})$ that {maintains} the same total consumed resource per group as the optimal action $\bm{a}^*$ under state $\bm{s}$, \ie
\begin{equation}\label{eq_constructed_feasible_equal}\begin{aligned}
&\sum_{i\in \mathcal{K}_n^{m, \tau}(\bm{s})} a_n^{i, *} = \sum_{i\in \mathcal{K}_n^{m, \tau}(\bar{\bm{s}})} \bar{a}_n^i, \; \forall \; n, m, \tau,
\end{aligned}\end{equation}
{while post-processing workloads are equal or
preserving the ordering in \eqref{eq:Thm1ProofCase1}.}
\end{lemma}

\begin{IEEEproof}
{From Eqs. \eqref{eq:Thm1ProofCase1} and \eqref{eq:Thm1ProofCase2},
we can establish that for each group} $\mathcal{K}_n^{m, \tau}(\bm{s})$,
there exists ${\epsilon_n^{m, \tau}}>0$ such that the remaining workloads under state $\bar{\bm{s}}$ satisfy
\begin{subnumcases}
{\bar{d}^i=}
d^i, & ${i \neq j_n^{m, \tau}, k_n^{m, \tau},}$\label{eq_case3c} \\
d^i + {\epsilon_n^{m, \tau}}, & $i = {j_n^{m, \tau}},$\label{eq_case1c}\\
d^i - {\epsilon_n^{m, \tau}}, & $i = {k_n^{m, \tau}}.$ \label{eq_case2c}
\end{subnumcases}

{We now construct the feasible action $\bar{\bm{a}}$ by considering three distinct cases.}
\begin{enumerate}
\item[C1:]
{For jobs not in the differing pair (\ie $i \neq j_n^{m, \tau}$ and $i \neq k_n^{m, \tau}$), we maintain the optimal action:}
\begin{equation} \label{eq_action_construct21}
\bar{a}_n^i = a_n^{i,*},  \; \forall \; i \neq j_n^{m, \tau}, k_n^{m, \tau}.
\end{equation}
{This construction ensures equal post-processing workloads under both actions $\bar{a}_n^i$ and $a_n^{i, *}$.}

\item[C2:]
{When the post-processing workloads of the two differing jobs satisfy}
$d^{j_n^{m, \tau}} - a_n^{j_n^{m, \tau}, *} \geq d_n^{k_n^{m, \tau}} - a_n^{k_n^{m, \tau}, *}$,
we construct:
\begin{subequations}\label{eq_construct_case11}
\begin{equation}
\bar{a}_n^{j_n^{m, \tau}} = a_n^{j_n^{m, \tau}, *} + {\epsilon_n^{m, \tau}},
\end{equation}
\begin{equation}
\bar{a}_n^{k_n^{m, \tau}} = a_n^{k_n^{m, \tau}, *} - {\epsilon_n^{m, \tau}}.
\end{equation}
\end{subequations}
{By Eqs. \eqref{eq_case1c}-\eqref{eq_case2c} and feasibility of $\bm{a}^*$, these actions satisfy constraints \eqref{eq:action1} and \eqref{eq:action2} while achieving equal post-processing workloads.}

\item[C3:]
{When} $d^{j_n^{m, \tau}} - a_n^{j_n^{m, \tau}, *} < d_n^{k_n^{m, \tau}} - a_n^{k_n^{m, \tau}, *}$, we consider two subcases:
\begin{enumerate}
\item If $a_n^{j_n^{m, \tau}, *}$ and $a_n^{k_n^{m, \tau}, *}$ are feasible for processing workloads $\bar{d}^{j_n^{m, \tau}}$ and $\bar{d}^{k_n^{m, \tau}}$ respectively, {we apply the construction from Case C1 in Eq. \eqref{eq_action_construct21}.}

\item Otherwise, {by the infeasibility of actions $a_n^{j_n^{m, \tau}, *}$ and $a_n^{k_n^{m, \tau}, *}$, we must have}
\begin{subequations}
\begin{equation}\label{eq_infeasible}
 a_n^{k_n^{m, \tau}, *} > {\epsilon_n^{m, \tau}},
\end{equation}
\begin{equation}
\bar{d}^{k_n^{m, \tau}} - a_n^{k_n^{m, \tau}, *} = -{\delta_n^{m, \tau}} ,
\end{equation}
\end{subequations}
{where} $0 < {\delta_n^{m, \tau}} < {\epsilon_n^{m, \tau}}$.
We construct:
\begin{subequations}\label{eq_construct_case22}
\begin{equation}
\bar{a}_n^{j_n^{m, \tau}} = a_n^{j_n^{m, \tau}, *} + {\tilde{\epsilon}_n^{m, \tau}},
\end{equation}
\begin{equation}
\bar{a}_n^{k_n^{m, \tau}} = a_n^{k_n^{m, \tau}, *} - {\tilde{\epsilon}_n^{m, \tau}},
\end{equation}
\end{subequations}
where ${\tilde{\epsilon}_n^{m, \tau}} \in ({\delta_n^{m, \tau}}, {\epsilon_n^{m, \tau}})$,
{preserving the ordering in Eq. \eqref{eq:Thm1ProofCase1}.}

\end{enumerate}

According to Eqs. \eqref{eq_case1c}-\eqref{eq_case2c} and feasibility of $\bm{a}^*$, the constructed actions $\bar{a}_n^{i_n^{m, \tau}}$ and $\bar{a}_n^{j_n^{m, \tau}}$ in \eqref{eq_construct_case22} satisfy constraints \eqref{eq:action1} and \eqref{eq:action2}.
\end{enumerate}

{
The constructions provided in Eqs. \eqref{eq_action_construct21}, \eqref{eq_construct_case11}, and \eqref{eq_construct_case22} collectively establish that \eqref{eq:Thm1ProofCase2} hold.
Note that \eqref{eq:Thm1ProofCase2} and $\bm{a}^* \in \mathcal{A}(\bm{s})$ implies that \eqref{eq:action3} holds,
thereby proving the existence of a feasible action $\bar{\bm{a}} \in \mathcal{A}(\bar{\bm{s}})$ as in Lemma \ref{lemma:ActionConstruction}.
}

\end{IEEEproof}

{
Having established Lemma \ref{lemma:ActionConstruction}, we proceed to prove Eq. \eqref{eq:ValueOptimality} for the case where exactly two jobs per group have different workloads ($\mid \bm{d}_n^{m, \tau} \setminus \bar{\bm{d}}_n^{m, \tau} \mid = 2$). The proof employs bivariate induction on both the time horizon $\tau$ and the distance to exit $m-n$.}

\textbf{{Base case $\tau=1, m - n = 0$}}, \ie
jobs $j_n^{m, \tau}$ and $k_{n}^{m, \tau}$ will depart in the next time-slot.
Proving Eq. \eqref{eq:ValueOptimality} reduces to show:
\begin{equation}
\begin{aligned}
& V^*(\bm{s}) - V^*(\bar{\bm{s}}) \\
\geq &r(\bm{s}, \bm{a}^*) - r(\bar{\bm{s}}, \bar{\bm{a}}) \\
=  & \sum_n \sum_m
\big [q(d^{j_n^{m, 1}} - a_n^{j_n^{m, 1}, *}) - q(d^{k_n^{m, 1}} - a_n^{k_n^{m, 1}, *}) \\
&\quad\quad\quad  -  q(\bar{d}^{j_n^{m, 1}} - \bar{a}_n^{j_n^{m, 1}}) + q(\bar{d}^{k_n^{m, 1}} - \bar{a}_n^{k_n^{m, 1}})  \big ] \\
\geq \, & 0,
\end{aligned}
\end{equation}
where $\bar{\bm{a}}$ {is constructed via}
Lemma \ref{lemma:ActionConstruction}.
{The first inequality is from the feasibility $\bar{\bm{a}}$ under state $\bar{\bm{s}}$, and the last inequality} follows from the convexity of non-completion penalty function.

Suppose that Theorem \ref{thm:ValueFunction} holds for any $\tau = k$ and $m-n = l$, we prove that Eq. \eqref{eq:ValueOptimality} also holds for any $\tau > k$ and $m-n > l$ in the following two induction steps.

\textbf{Induction Step 1 ($\tau = k+1, m - n = l$)}.

{Assuming Theorem \ref{thm:ValueFunction} for $\tau=k$ and $m-n=l$, consider states $\bm{s}'$ and $\bar{\bm{s}}'$ evolving from $\bm{s}$ and $\bar{\bm{s}}$ under actions $\bm{a}^*$ and $\bar{\bm{a}}$, respectively. }
The two states differ only in workloads of jobs $j_n^{m,k}$ and $k_n^{m,k}$. Since workload's evolution is deterministic for existing jobs, $P_{\bm{s}' \mid \bm{s}, \bm{a}^*} = P_{\bar{\bm{s}}' \mid \bar{\bm{s}}, \bar{\bm{a}}}$, yielding:
\begin{equation}
\begin{aligned}
& V^*(\bm{s}) - V^*(\bar{\bm{s}}) \\
\geq & r(\bm{s}, \bm{a}^*) -  r(\bar{\bm{s}}, \bar{\bm{a}}) + \sum_{\bm{s}'} P_{\bm{s}' \mid \bm{s}, \bm{a}^*} [ V^*(\bm{s}')
- V^*(\bar{\bm{s}}')]  \\
=  & \sum P_{\bm{s}' \mid \bm{s}, \bm{a}^*} [V^*(\bm{s}') - V^*(\bar{\bm{s}}')] \\
\geq \, & 0,
\end{aligned}
\end{equation}
where the first inequality is from the feasibility of action $\bar{\bm{a}}$ under state $\bar{\bm{s}}$, and the equality is due to Lemma \ref{lemma:ActionConstruction}, and the last inequality is from the induction hypothesis when $\tau = k$. We therefore conclude that Theorem {\ref{thm:ValueFunction}} holds for $\tau = k+1$ and $m - n = l$.

\textbf{Induction Step 2 ($m - n = l + 1, \tau = k$)}.

{Assuming the theorem holds for $\tau=k$ and $m-n=l$, in this step we evaluate state-action trajectories under the optimal and constructed actions for {$m-n = l+1$}. }
Let $\mathcal{T}_{t: t+k}: \{ \bm{s}_t = \bm{s}, \bm{a}_t = \bm{a}^*, \bm{s}_{t+1}, \bm{a}_{t+1}^*,  \cdots, \bm{s}_{t+k}\}$ be the state-action trajectories visited under the optimal control policy starting from state $\bm{s}$.
Let $P_{\mathcal{T}_{t : t+k}}$ denote the probability of visiting this trajectory.
Similarly, we define $\bar{\mathcal{T}}_{t: t+k}: \{ \bm{s}_t = \bar{\bm{s}}, \bm{a}_t = \bar{\bm{a}}, \bar{\bm{s}}_{t+1}, \bar{\bm{a}}_{t+1},  \cdots, \bar{\bm{s}}_{t+k}\}$ as the trajectories visited under the constructed actions (from Lemma \ref{lemma:ActionConstruction}) starting from state $\bar{\bm{s}}$, with $P_{\bar{\mathcal{T}}_{t : t+k}}$ being its corresponding probability.

By analogy to the argument in the induction step 1, the two state trajectories differ only in the remaining {workload}s of jobs $j_n^{m, k}$ and $k_n^{m, k}$. Since the transitions of these remaining workloads of jobs are deterministic, we have $P_{\mathcal{T}{t : t+k}} = P_{\bar{\mathcal{T}}_{t : t+k}}$. We then have:
\begin{equation}\label{eq:ValFnTraj} \begin{aligned}
& V^*(\bm{s}) - V^*(\bar{\bm{s}}) \\
\geq & \sum_{\mathcal{T}_{t:t+k}} P_{\mathcal{T}_{t:t+k}} \big [ \sum_{t}^{t+k} r(\bm{s}_{t}, \bm{a}_t^*) + V^*(\bm{s}_{t+k}) \big ] \\
& \quad - \sum_{\bar{\mathcal{T}}_{t:t+k}} P_{\bar{\mathcal{T}}_{t:t+k}} \big [ \sum_{t}^{t+k} r(\bar{\bm{s}}_{t}, \bar{\bm{a}}_t) + V^*(\bar{\bm{s}}_{t+k}) \big ] \\
& = \sum_{\bar{\mathcal{T}}_{t:t+k}} P_{\bar{\mathcal{T}}_{t:t+k}} [V^*(\bm{s}_{t+k}) - V^*(\bar{\bm{s}}_{t+k})] \\
& \geq 0,
\end{aligned}\end{equation}
where first inequality is due to the feasibility of the sequence of constructed actions, the equality is due to Eq. \eqref{eq_constructed_feasible_equal}, and the last inequality is from Lemma \ref{lemma:ActionConstruction} and the induction hypothesis when $m - n = l$.

{Having established both the base case and inductive steps, we show that Theorem {\ref{thm:ValueFunction}} holds when $| \mathcal{B}_n^{m, \tau}(\bm{s}) |  \leq 2$ for all $\mathcal{K}_n^{m, \tau}({\bm{s}})$.}

\subsection{$| \mathcal{B}_n^{m, \tau}(\bm{s}) |  > 2, \; \exists \; \mathcal{K}_n^{m, \tau}({\bm{s}})$}\label{apx:thm1B}
{
We now address the general case where some groups contain more than two jobs with distinct remaining workloads.
The proof reduces this case to the previously established result in Section \ref{apx:thm1A} by constructing a sequence of intermediate states where consecutive pairs differ in at most two jobs' workloads. }

We begin with a key proposition from majorization theory.
\begin{proposition} [\cite{marshall1979inequalities}] \label{def_majorize_iterative}
For any two distinct states $\bm{d}$ and $\bar{\bm{d}}$ satisfying $\bm{d} \succ \bar{\bm{d}}$, there exists an intermediate state $\hat{\bm{d}}$ that satisfies:
(1) $\bm{d} \succ \hat{\bm{d}} \succ \bar{\bm{d}}$;
(2) $\hat{\bm{d}}$ {shares at least one more identical element with} $\bar{\bm{d}}$ than $\bm{d}$ {does};
(3) $\bm{d}$ and $\hat{\bm{d}}$ differ in at most two elements.
\end{proposition}

{
Let $H(\bm{s}) \doteq \max_{n, m, \tau} | \mathcal{B}_n^{m, \tau}(\bm{s}) |$ denote the maximum number of jobs with distinct workloads between states $\bm{s}$ and $\bar{\bm{s}}$ within any group.
Proposition \ref{def_majorize_iterative} ensures the existence of a sequence of $H(\bm{s})$ states connecting $\bm{d}$ to $\bar{\bm{d}}$, where any two consecutive states differ in at most two jobs' workloads per group.
By applying the result from Section \ref{apx:thm1A} iteratively $H(\bm{s})-1$ times along this sequence, we establish Theorem {\ref{thm:ValueFunction}} for the case when $| \mathcal{B}_n^{m, \tau}(\bm{s}) |  > 2$ for some $ \mathcal{K}_n^{m, \tau}({\bm{s}})$.}

Combining the results established in Sections \ref{apx:thm1A}  and \ref{apx:thm1B}, we conclude that Theorem {\ref{thm:ValueFunction}} holds in the general case.

\section{Proof of Theorem \ref{Thm:1}}\label{apx_thm1}

We first show that under any system state $\bm{s}$, the {threshold-characterized} action $\bar{\bm{a}}$ leads to at most the same immediate cost as the original action $\bm{a}$:
\begin{equation}\label{eq:StageCostOptimality}\begin{aligned}
&r(\bm{s}, \bm{a}) -  r_t(\bm{s}, \bar{\bm{a}}) \\
= &\sum_n \sum_{i \in \mathcal{J}_{n}(\bm{s})} [q(d_n^i - a_n^i) - q(d_n^i - \bar{a}_n^{i})]  \\
\geq & 0,
\end{aligned}\end{equation}
where {the processing-cost terms cancel because the threshold-characterized action consumes the same resource on each server (Proposition~\ref{prop:existence}), so the processing cost is identical under any per-server price, and} the inequality on the non-completion penalties follows from Lemma \ref{lemma:demandOrder}, convexity of function $q(\cdot)$ and Karamata's inequality \cite{karamata1932inegalite}.

We then show that for the two evolved states $\bm{s}'$ and $\bar{\bm{s}}'$ (with the same visiting probability $P_{\bm{s}' \mid \bm{s}, \bm{a}} =  P_{ \bar{\bm{s}}' \mid \bm{s}, \bar{\bm{a}}}$) from $\bm{s}$ under different actions $\bm{a}$ and $\bar{\bm{a}}$, we have
\begin{equation}\label{eq:ValueFnOptimality}
\beta \sum_{\bm{s}'} P_{\bm{s}' \mid \bm{s}, \bm{a}^*} [ V^*(\bm{s}')  -
 V^{*} (\bar{\bm{s}}{'}) ] \geq 0,
\end{equation}
where the inequality is from Lemma \ref{lemma:demandOrder} and Theorem {\ref{thm:ValueFunction}}.

Combining the results in \eqref{eq:StageCostOptimality} and \eqref{eq:ValueFnOptimality}, we conclude that  Eq. \eqref{eq:Optimality} holds.

\bibliographystyle{IEEEtran}
\bibliography{references_tac}

\begin{IEEEbiography}
[{\includegraphics[width=1in,height=1.25in,clip,keepaspectratio]{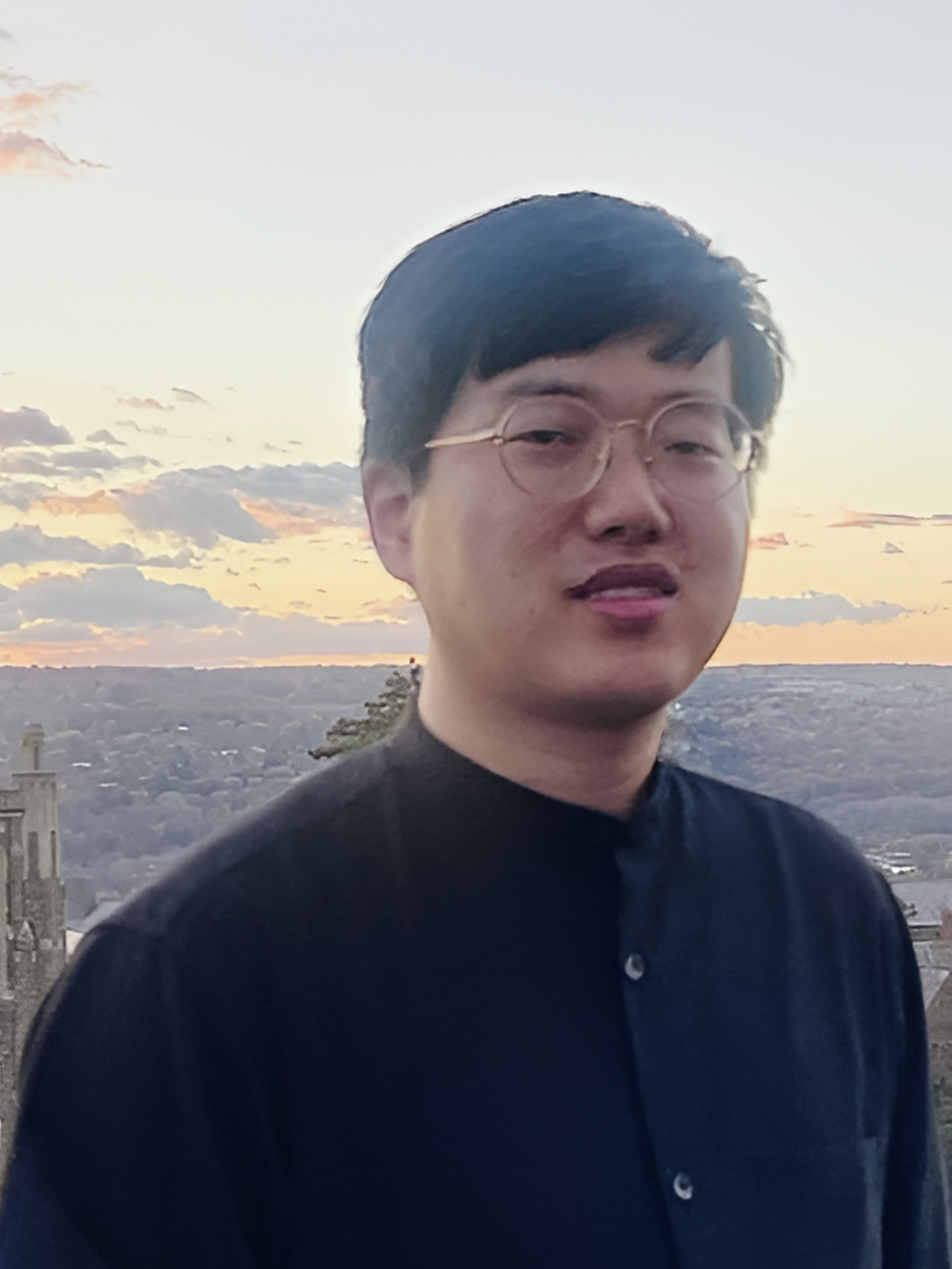}}]
{Liangliang Hao}  (Member, IEEE)  received the B.S. degree in Electrical Engineering from the School of Electrical Engineering and Automation, Wuhan University, Wuhan, China, in 2016, and the Ph.D. degree in Mechanical and Automation Engineering from the Chinese University of Hong Kong, Hong Kong SAR, China, in 2022.

From 2022 to 2023, he was a Postdoctoral Research Associate with the School of Electrical and Computer Engineering, Cornell University, Ithaca, NY, USA. He is currently a Professor with the School of Control Science and Engineering, Shandong University, Jinan, China. His research interests include stochastic optimal control, electric vehicle charging scheduling, power system optimization and control. He is a recipient of the Excellent Young Scientists Fund (Overseas) of NSFC.
\end{IEEEbiography}

\begin{IEEEbiography}
[{\includegraphics[width=1in,height=1.25in,clip,keepaspectratio]{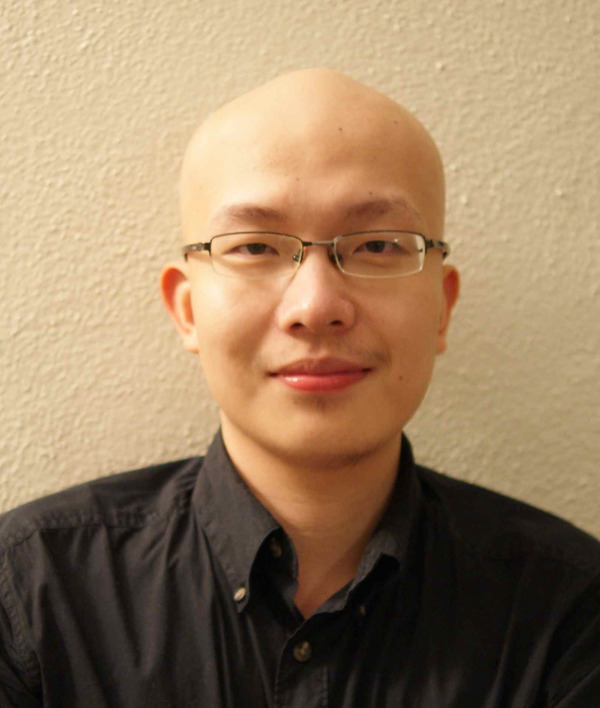}}]
{Yunjian Xu} (Member, IEEE) received the B.S. and M.S. degrees in electronic engineering from Tsinghua University, Beijing, China, in 2006 and 2008, respectively, and the Ph.D. degree from the Massachusetts Institute of Technology (MIT), Cambridge, MA, USA, in 2012.

He was a CMI (Center for the Mathematics of Information) Postdoctoral Fellow with the California Institute of Technology, Pasadena, CA, USA, from 2012 to 2013. He is currently an Associate Professor with the Department of Mechanical and Automation Engineering, The Chinese University of Hong Kong. He was an Assistant Professor with the Singapore University of Technology and Design from 2013 to 2017. His research interests lie in robust reinforcement learning, stochastic optimal control, power system control and optimization, and wholesale electricity market. He was a recipient of the MIT-Shell Energy Fellowship.

\end{IEEEbiography}

\begin{IEEEbiography}[{\includegraphics[width=1in,height=1.25in,clip,keepaspectratio]{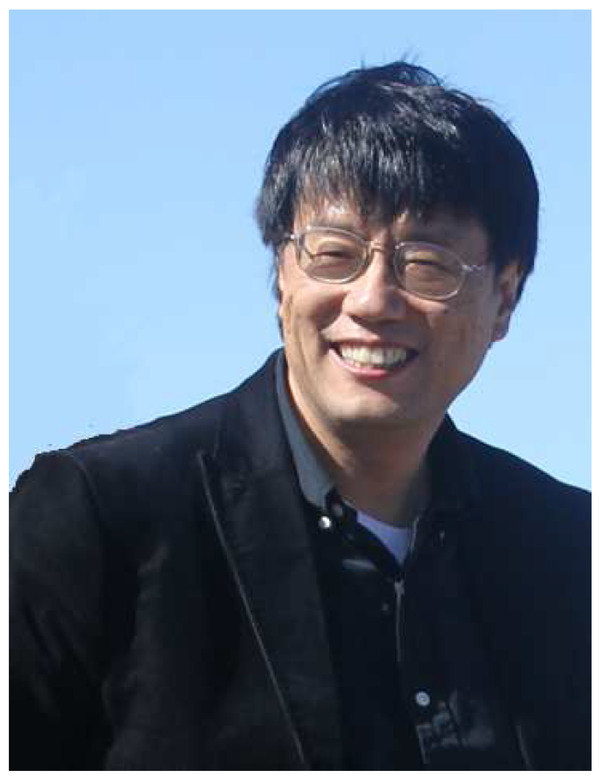}}]
{Lang Tong} (Fellow, IEEE) received the B.E. degree from Tsinghua University, Beijing, China, in 1985, and the Ph.D. degree from the University of Notre Dame, USA, in 1991.

He was a Post-Doctoral Research Affiliate with Stanford University. He held visiting positions at Stanford University, the University of California at Berkeley, the Delft University of Technology, and the Chalmers University of Technology, Sweden. He is currently the Irwin and Joan Jacobs Professor of Engineering and the Cornell Site Director of the Power Systems Engineering Research Center (PSERC), Cornell University, Ithaca, NY, USA. His research interests include energy and power systems, electricity markets, smart grids, and the electrification of transportation systems. His expertise lies in data analytics, machine learning, optimization, and market design. He received publication awards from the IEEE Signal Processing Society, the IEEE Communications Society, and the IEEE Power and Energy Systems Society. He was the 2018 Fulbright Distinguished Chair in Alternative Energy.
\end{IEEEbiography}

\end{document}